\documentclass[twocolumn]{aastex631}

\journalinfo{Accepted for publication in The Astrophysical Journal}
\shorttitle{FRB--Galaxy--CMB Lensing 3$\times$2-Point Analysis}
\shortauthors{Zhai, Wang, \& Dai}

\usepackage{amssymb}
\usepackage{graphicx}
\usepackage{amsmath}
\usepackage{xurl}

\begin{document}

\title{Measuring the diffuse baryon fraction with a \texorpdfstring{3$\times$2-point}{3x2-point} analysis of fast radio bursts, galaxies, and cosmic microwave background lensing}

\correspondingauthor{F. Y. Wang}
\email{fayinwang@nju.edu.cn}

\author[0000-0001-7176-8170]{Dao-Hong Zhai}
\affiliation{School of Astronomy and Space Science, Nanjing University, Nanjing 210093, China}

\author[0000-0003-4157-7714]{F. Y. Wang}
\affiliation{School of Astronomy and Space Science, Nanjing University, Nanjing 210093, China}
\affiliation{Key Laboratory of Modern Astronomy and Astrophysics (Nanjing University), Ministry of Education, Nanjing 210093, China}

\author[0000-0002-7835-8585]{Z. G. Dai}
\affiliation{Department of Astronomy, School of Physical Sciences, University of Science and Technology of China, Hefei 230026, China}

\begin{abstract}

Fast radio bursts (FRBs) provide a direct probe of the ionized baryons along cosmological sightlines through their dispersion measures (DMs). Cross-correlation between FRBs and tracers of large-scale structure offers an independent way to constrain $f_{\rm diffuse}$, an effective fraction of cosmic baryons in the diffuse intergalactic and halo-associated gas. In this paper, we measure the angular cross-power spectrum between CHIME FRB DMs and DESI Legacy Imaging Surveys luminous red galaxies (LRGs) in three tomographic redshift bins. The high number density and redshift information of the LRG sample allow the foreground DM field to be densely traced and tomographically separated. We combine the DM-galaxy cross-spectrum with the galaxy auto-spectrum and the cross-spectrum between galaxies and CMB lensing in a 3$\times$2-point analysis, which calibrates the halo occupation distribution and the matter clustering amplitude. We introduce baryon acoustic oscillation (BAO) data and the Big Bang nucleosynthesis (BBN) prior to reduce degeneracies with cosmological parameters. We measure the three angular power spectra using a catalog-based pseudo-$C_\ell$ estimator, calculate their full joint Gaussian covariance, and model them under the Limber approximation. A joint eleven-parameter Markov chain Monte Carlo (MCMC) analysis over $70\leq\ell<731$ yields $f_{\rm diffuse}=0.614^{+0.423}_{-0.420}$. Our analysis provides a proof of concept for a multi-tracer framework that combines FRB DMs, galaxies, CMB lensing, BAO, and BBN information to reduce degeneracies and constrain the diffuse ionized baryon fraction. Uncertainties in host contributions and FRB redshift distributions remain key limitations.

\end{abstract}


\section{Introduction}
\label{sec:introduction}

Precision measurements of the cosmic microwave background (CMB) and primordial element abundances have established the cosmic baryon density with high accuracy \citep{Cooke2018,Aghanim2020}. In the late Universe, these baryons are distributed among stars, cold gas in galaxies, and a much larger component of diffuse ionized gas found throughout the cosmic web and around galaxies, groups, and clusters \citep{Shull2012,Connor2025}. The abundance and spatial distribution of this diffuse component provide important information about galaxy formation and astrophysical feedback, which transports gas from galaxies and their halos into the surrounding large-scale structure and alters the matter distribution \citep{Connor2025}. In this work, $f_{\rm diffuse}$ denotes an effective diffuse baryon fraction in the Macquart relation, corresponding to $f_d$ in \citet{Connor2025}. It includes gas in the intergalactic medium (IGM) and the ionized circumgalactic medium (CGM) of intervening halos. Identifying all foreground halos and specifying their CGM distributions remain challenging, so we infer their combined contribution together with IGM baryons statistically. This effective fraction describes the diffuse ionized baryon content within corresponding electron model and its component definitions.

Fast radio bursts (FRBs) are bright, millisecond-duration radio transients at extragalactic distances \citep{Lorimer2007,Zhang2023}. Their radio pulses experience a frequency-dependent propagation delay characterized by the dispersion measure (DM), which is proportional to the integrated free-electron density along the line of sight. The observed DM can be decomposed as ${\rm DM}_{\rm obs}={\rm DM}_{\rm ISM}+{\rm DM}_{\rm halo}+{\rm DM}_{\rm diffuse}+{\rm DM}_{\rm host}/(1+z)$, where the terms describe contributions from the Milky Way interstellar medium, the Milky Way halo, diffuse gas in the IGM and intervening halos, and the FRB host environment, respectively \citep{McQuinn2014,Prochaska2019,Zhang2020,Zhang2021}. 
The precise DMs are promising cosmological probes \citep{Wang2026}.
After the Galactic contributions are removed, the cosmological DM (${\rm DM}_{\rm exc}$) provides an independent measure of baryons along the propagation path. This property has enabled measurements of the mean baryon content using localized FRBs \citep{Walters2018,Walters2019,Li2020,Macquart2020,Dai2021,Yang2022,Connor2025}. Large samples of non-localized FRBs, such as those reported in the second catalog of the Canadian Hydrogen Intensity Mapping Experiment (CHIME) FRB project (hereafter Catalog 2), provide substantially greater statistical power, but their interpretation is limited by uncertain source redshifts, host DM scatter, and finite localization precision \citep{FRBCollaboration2026}. Cross-correlating their DMs with foreground tracers of large-scale structure isolates the electron contribution associated with cosmic density fluctuations while suppressing DM components that are uncorrelated with the foreground structures \citep{RafieiRavandi2021,Wang2025}.

Galaxy surveys and weak gravitational lensing provide complementary views of large-scale structure. The high number density of galaxies enables dense sampling of the density field and reduces shot noise, while redshift information allows the galaxy population to be divided into tomographic bins that trace the evolution of structures \citep{Zhou2023,Sailer2025}. However, galaxies are biased tracers, and their relation to the matter distribution depends on how they occupy the dark matter halos. Weak lensing, on the other hand, probes the projected matter distribution through the deflection of light by intervening gravitational potentials. Galaxy weak lensing measures the distortion of background galaxy shapes, while CMB lensing reconstructs the deflection of CMB temperature and polarization anisotropies accumulated along the line of sight \citep{Okamoto2003,Lewis2006,Kilbinger2015}. Unlike galaxy weak lensing, CMB lensing does not require measurements or prior assumptions about the intrinsic shapes of source galaxies. Its convergence, $\kappa$, is a spin-0 scalar field, which facilitates cross-correlations with other scalar tracers.

As a result, these probes are naturally complementary and their combination could be extremely powerful \citep{Wang2025,Sailer2025,Sharma2026}. The FRB DM auto-power spectrum is strongly limited by the low number density of current FRB samples and by the large scatter in the host and local DM contributions \citep{Sharma2026}. Moreover, the signal of FRB DMs depends not only on $f_{\rm diffuse}$ but also on cosmological parameters, the clustering of matter, and the redistribution of gas by baryonic feedback. These dependencies can produce substantial parameter degeneracies when FRB statistics are analyzed alone. Cross-correlating FRB DMs with foreground galaxies suppresses observational errors that are uncorrelated with the galaxy density field, while the much larger number of galaxies provides a densely sampled foreground tracer that compensates for the limited FRB number density \citep{RafieiRavandi2021,Wang2025,FRBCollaboration2026}.

We further extend this approach to a 3$\times$2-point analysis that jointly models the DM-galaxy cross-power spectrum, the galaxy auto-power spectrum, and the galaxy-CMB lensing cross-power spectrum. The latter two observables constrain the galaxy-halo connection and calibrate the relation between galaxies and the underlying matter field. Their combination reduces degeneracies between galaxy occupation and the matter clustering amplitude in the inference of $f_{\rm diffuse}$ \citep{Sharma2026}. Furthermore, we combine the 3$\times$2-point measurements with baryon acoustic oscillation (BAO) data and a Big Bang nucleosynthesis (BBN) prior on $\Omega_bh^2$. These external constraints calibrate the cosmic distance scale and mean baryon density, further reducing cosmological degeneracies in the joint inference \citep{Cooke2018,Aghanim2020}. We quantify the roles of CMB lensing and BAO by comparing fits with different data combinations in Section~\ref{subsec:data_combinations}.

The use of FRBs as a baryon census probe was proposed before large samples of localized events became available \citep{McQuinn2014}. With the observed DM-redshift relation, the growing localized FRB samples have been used to constrain $f_{\rm diffuse}$ while accounting for stochastic IGM and host-galaxy contributions \citep{Macquart2020,Yang2022,Wang2023}. Foreground reconstructions have also begun to separate the IGM and CGM contributions along individual sightlines \citep{Khrykin2024}, while \citet{Connor2025} used a larger localized sample to partition the diffuse baryons between the IGM and halos, favoring a gas-rich cosmic web. At the two-point level, \citet{RafieiRavandi2021} demonstrated statistical cross-correlations between CHIME FRBs and tracers of large-scale structure. Using CHIME Catalog 2, \citet{Wang2025} reported the first definitive detection of the DM-galaxy angular cross-power spectrum and demonstrated its sensitivity to feedback parameters. Separately, \citet{Sharma2026} developed the DM-galaxy 3$\times$2-point formalism and showed through forecasts that combining auto- and cross-correlations can break degeneracies between cosmology and baryonic physics, while recent multi-tracer measurements have further demonstrated the observational potential of FRB DM cross-correlations \citep{Sharma2026b}. More recently, \citet{Raikman2026} showed that binning FRB number-density fluctuations in DM space retains additional information beyond the conventional DM-galaxy cross-spectrum and can help separate electron clustering from the intrinsic clustering of FRB sources.

This paper is organized as follows. Section~\ref{sec:data} describes the observational data and their processing. Section~\ref{sec:measurement} presents the measurements of the angular power spectra, and Section~\ref{sec:theory} describes their theoretical modeling. Section~\ref{sec:inference} presents the parameter inference strategy. Section~\ref{sec:result} presents our parameter constraints. Discussions of extra parameters and our conclusions are presented in Section~\ref{sec:discussion}.

\section{Data and preprocessing}
\label{sec:data}

\subsection{DESI Legacy Imaging Surveys luminous red galaxies}

We use the extended luminous red galaxy (LRG) sample constructed from Data Release 9 (DR9) of the Dark Energy Spectroscopic Instrument (DESI) Legacy Imaging Surveys (LIS) \citep{Dey2019,Zhou2023}. Compared with the main DESI LRG selection, the extended sample has a much higher angular number density. The higher density reduces the galaxy shot-noise contribution, which is particularly useful when cross-correlating with the much sparser FRB sample. We use the imaging sample rather than the current DESI spectroscopic LRG sample because the latter contains fewer galaxies and has a substantially smaller overlap with the CHIME footprint.

The galaxies are assigned to four redshift bins using the improved photometric redshifts provided by \citet{Zhou2023}. The bin edges are $z_{\rm phot}=(0.400,\,0.545,\,0.719,\,0.854,\,1.010)$. These improved photometric redshifts are used only to assign individual galaxies to these bins. For theoretical calculations, we instead use the spectroscopically calibrated redshift distribution, $n_i(z)$, supplied for each bin by \citet{Zhou2023}. This distinction accounts for the scatter in the photometric redshifts and avoids treating the photometric bin boundaries as exact limits on the true galaxy redshifts.

We apply the same angular selection to the galaxy and random catalogs as described in \citet{Zhou2023}. We require at least two observations in each of the $g$, $r$, and $z$ bands, retain objects with $\mathtt{lrg\_mask}=0$, and restrict the Galactic extinction to $E(B-V)<0.15$. We also remove the region with declination ${\rm Dec}<-10.5^\circ$ and right ascension $120^\circ<{\rm RA}<260^\circ$, and exclude pixels with stellar density above 2500 in the supplied $N_{\rm side}=64$ stellar-density map. Each galaxy is assigned the imaging-systematics weight provided with the catalog, while the random points are assigned unit weights.

\subsection{CHIME fast radio bursts}

We use FRBs from the CHIME Catalog 2 \citep{FRBCollaboration2026}. We first remove catalog entries marked as unsuitable for population studies, events with invalid positions or DMs, and sub-bursts associated with the same event. For repeating sources, only one burst is retained so that a single sky position is not counted multiple times. The Galactic disk contribution, ${\rm DM}_{\rm MW}$, is estimated using the NE2001 free-electron model \citep{Cordes2002}. We retain FRBs satisfying ${\rm DM}_{\rm MW}<100\ {\rm pc\,cm^{-3}}$ to reduce sensitivity to uncertain Galactic DM corrections. We define the extragalactic DM as ${\rm DM}_{\rm exc}={\rm DM}_{\rm obs}-{\rm DM}_{\rm MW}$.

We estimate a pseudo-redshift posterior for each FRB using the DM-based Bayesian method, the same as that described in \citet{Gao2025}. For each galaxy bin, we construct a background FRB sample by requiring the median pseudo-redshift, $z_{50}$, to exceed the upper photometric-redshift boundary of that galaxy bin. The four selections are therefore $z_{50}>0.545$, $0.719$, $0.854$, and $1.010$, containing 1251, 850, 608, and 452 FRBs, respectively. This selection increases the probability that the galaxies are in front of the FRBs, as required for the foreground electron distribution traced by the galaxies to contribute to the observed FRB DMs.

The pseudo-redshift median is used only as a coarse selection variable. A DM-based pseudo-redshift remains sensitive to the assumed IGM and source-environment contributions, and a single posterior median does not represent the full redshift uncertainty of an individual FRB. Our selection is therefore intended mainly to reject sources that are likely to lie well in front of a given galaxy bin, rather than to assign precise FRB redshifts. In this respect, it is similar to selecting background samples with DM thresholds \citep{Sharma2026b,Raikman2026}. When constructing the FRB kernel for the theoretical power spectra, we stack the full posterior probability density functions of the selected FRBs in the corresponding sample, including their probability tails below the selection threshold.

Large values of ${\rm DM}_{\rm exc}$ do not necessarily imply high redshift, because an FRB may have a large source or host contribution. The highest-threshold sample contains only 452 events and is more sensitive to individual sources. As a result, we conservatively retain the first three galaxy-FRB pairs for the fiducial analysis and use the fourth pair for supplementary checks. Section~\ref{subsec:consistency} presents the DM-shuffle test for all four galaxy-FRB pairs.

\subsection{Planck CMB lensing}

We use the thermal Sunyaev-Zel'dovich-deprojected (tSZ-deprojected) CMB lensing reconstruction from the Planck 2018 public release (PR3), distributed as \texttt{COM\_Lensing-Szdeproj\_4096\_R3.00} \citep{PlanckLensing2020}. This reconstruction is derived from a temperature map in which the tSZ spectral response was explicitly deprojected during component separation. We subtract the supplied lensing mean field and transform the cleaned coefficients into a Hierarchical Equal Area isoLatitude Pixelation (HEALPix) convergence map at $N_{\rm side}=2048$. The resulting map is then combined with the adopted analysis mask when measuring the angular power spectra.

The tSZ-deprojected map is important for the galaxy-CMB lensing cross-correlation. Because the tSZ signal is sourced mainly by halos and therefore correlates with the LRG density field, the leakage can generate a significant contribution to the measured galaxy-lensing spectrum. \citet{Chen2022} showed that the resulting bias is present in Planck lensing-galaxy cross-correlations and cannot be fully removed by masking known galaxy clusters. We therefore adopt the PR3 tSZ-deprojected product as our fiducial lensing map, accepting its higher reconstruction noise in exchange for improved control of this correlated foreground. We also repeat the analysis with a Planck public release 4 (PR4) reconstruction \citep{Carron2022}, as described in Section~\ref{subsec:consistency}.

\section{Angular power-spectrum measurements}
\label{sec:measurement}

We measure the galaxy auto-power spectrum, $C_\ell^{gg}$, the galaxy-CMB lensing cross-power spectrum, $C_\ell^{g\kappa}$, and the DM-galaxy cross-power spectrum, $C_\ell^{Dg}$, using the pseudo-$C_\ell$ estimator implemented in \texttt{NaMaster} \citep{Alonso2019}, where $D$ denotes the extragalactic DM overdensity evaluated at the FRB positions. For each selected background sample, we subtract its own mean DM, $D_{i}={\rm DM}_{{\rm exc}}-\overline{{\rm DM}}_{{\rm exc},i}$. The three sample means are $960.31$, $1112.48$, and $1245.12\ {\rm pc\,cm^{-3}}$, respectively. We represent the CMB lensing convergence map and its mask with an \texttt{NmtField} object. The FRB DM field is constructed with \texttt{NmtFieldCatalog}, using the FRB sky positions and DM overdensity, while the galaxy density field is constructed with \texttt{NmtFieldCatalogClustering}, using the weighted LRG catalog together with the corresponding random catalog. The catalog-based estimators operate directly on the positions and weights of individual sources, without first assigning them to a pixelized map \citep{Wolz2025,Wang2025}. This treatment is particularly useful for the sparse FRB sample because it avoids introducing empty pixels or a resolution-dependent representation of the DM field. It also allows the angular selection function of the LRG sample to be specified directly by the random catalog. Moreover, the catalog-based formalism avoids pixel-window effects and small-scale aliasing associated with gridding discrete sources, while retaining the source weights and the detailed survey geometry \citep{Wolz2025}.

For each pair of fields, \texttt{NaMaster} first calculates the pseudo power spectrum. The incomplete and non-uniform sky coverage couples different spherical-harmonic modes, such that the expectation value of the pseudo-spectrum can be written schematically as $\langle\widetilde{C}_\ell^{XY}\rangle=\sum_{\ell'}M_{\ell\ell'}^{XY}C_{\ell'}^{XY}$, where $M_{\ell\ell'}^{XY}$ is the mode-coupling matrix determined by the angular weights of fields $X$ and $Y$. The spectra and their joint covariance are initially evaluated in 20 logarithmically spaced multipole bins between $\ell=70$ and $2000$. We then remove the highest six bins from every spectrum and the corresponding covariance rows and columns. This leaves 14 bins covering $70\leq\ell<731$ and a joint data vector of 126 bandpowers. The conservative upper limit reduces sensitivity to small-scale modeling uncertainties, consistent with discussions in previous works \citep{Zhou2023,Sailer2025,Sharma2026}.

We calculate the full joint Gaussian covariance with the catalog-based formalism of \citet{Wolz2026}, as implemented in \texttt{NaMaster}. For distinct-source terms, we use the improved narrow-kernel approximation (iNKA) with mode-coupled input spectra to account for the survey geometry \citep{GarciaGarcia2019,Nicola2021}. The covariance retains correlations across multipole bins, spectrum types, and redshift bins. We account for FRBs shared by the nested background samples by dividing the sources into disjoint groups according to sample membership. Cross-noise terms use the product of each shared source's DM offsets from the two sample means. We also include noise correlations from the random catalog shared by the galaxy bins. Controlled calculations verify these noise terms, their scaling with source weights, and the covariance assembly. The resulting 126-dimensional covariance is positive definite and is used directly in the joint likelihood.

\begin{figure*}[tp!]
    \centering
    \includegraphics[width=0.92\textwidth]{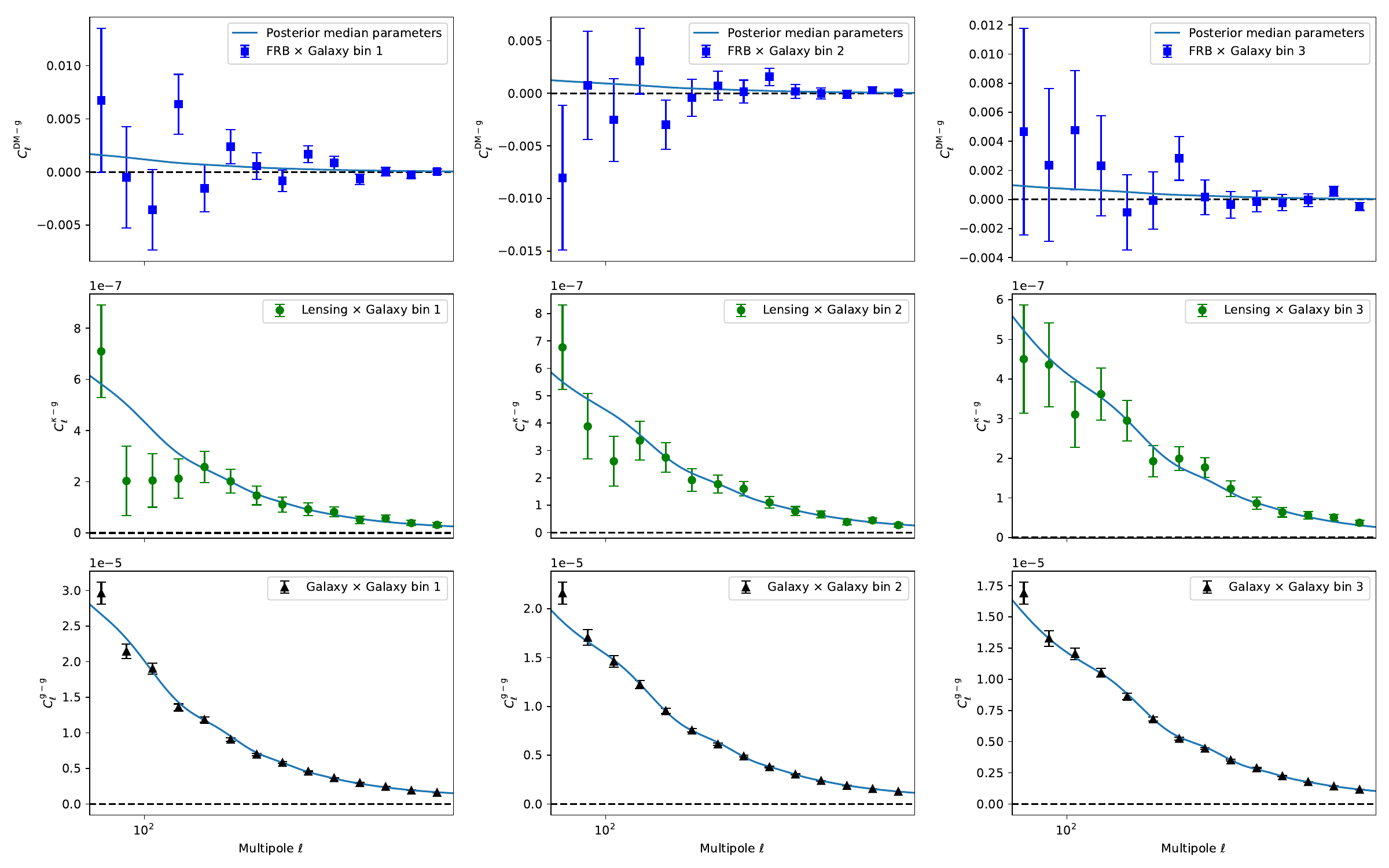}
    \caption{The measured angular power spectra and fitted theoretical curves in the three redshift bins. The $Dg$, $g\kappa$, and $gg$ spectra are plotted in the first, second, and third rows, respectively. Error bars are the square roots of the diagonal elements of the joint Gaussian covariance. The curves use the marginalized median of each parameter. Each column corresponds to a different redshift bin.}
    \label{fig:result}
\end{figure*}

For the galaxy auto-spectrum, the \texttt{NmtFieldCatalog\allowbreak Clustering} estimator analytically evaluates and subtracts the Poisson contribution from discrete self-pairs \citep{Wolz2025}. The reported $C_\ell^{gg}$ therefore represents the clustering signal and no additional constant shot-noise term is included in the theoretical model. As a consistency check, we independently estimate the Poisson level from the weighted mean angular number density, $N_\ell^{gg}=1/\bar{n}_{\rm eff}$. Restoring this contribution reproduces the corresponding uncorrected galaxy spectrum. We confirmed that the resulting amplitudes and scale dependence are consistent with previous measurements based on the same extended LRG sample \citep{Zhou2023,Sailer2025}. The final measured power spectra are shown in Fig.~\ref{fig:result}.

\section{Theoretical modeling}
\label{sec:theory}

We calculate the theoretical galaxy auto-power spectrum, galaxy-CMB lensing cross-power spectrum, and DM-galaxy cross-power spectrum under the Limber approximation \citep{Limber1953,LoVerde2008}, which replaces the full coupling between radial Fourier modes and spherical Bessel functions with the relation $k=(\ell+1/2)/\chi$, where $\chi$ is the comoving distance. For the $i$th redshift bin, the three angular power spectra are
\begin{equation}
\begin{split}
C_{\ell,i}^{gg}=\int_0^{\chi_{\rm H}}{\rm d}\chi\,&\frac{W_{g,i}^2(\chi)}{\chi^2} \\
&\times P_{gg}\left(k=\frac{\ell+1/2}{\chi},z(\chi)\right),
\end{split}
\label{eq:cl_gg_theory}
\end{equation}
\begin{equation}
\begin{split}
C_{\ell,i}^{g\kappa}=\int_0^{\chi_{\rm H}}{\rm d}\chi\,&\frac{W_{g,i}(\chi)W_\kappa(\chi)}{\chi^2} \\
&\times P_{gm}\left(k=\frac{\ell+1/2}{\chi},z(\chi)\right),
\end{split}
\label{eq:cl_gk_theory}
\end{equation}
and
\begin{equation}
\begin{split}
C_{\ell,i}^{Dg}=\int_0^{\chi_{\rm H}}{\rm d}\chi\,&\frac{W_{D,i}(\chi,\ell)W_{g,i}(\chi)}{\chi^2} \\
&\times P_{ge}\left(k=\frac{\ell+1/2}{\chi},z(\chi)\right).
\end{split}
\label{eq:cl_dg_theory}
\end{equation}
Here, $\chi_{\rm H}$ is the comoving distance to the horizon. The three calculations require the galaxy, CMB lensing, and FRB-DM weight functions, denoted by $W_g$, $W_\kappa$, and $W_D$, respectively. They also require the galaxy auto-power spectrum $P_{gg}$, the galaxy-matter cross-power spectrum $P_{gm}$, and the galaxy-electron cross-power spectrum $P_{ge}$.

For the fiducial model of $C_\ell^{Dg}$, we include the foreground electron-galaxy contribution from both the one- and two-halo terms of $P_{ge}$. An additional host-associated contribution can arise when an FRB and galaxies trace the same local structure, coupling the galaxy field to the host or local DM of the FRB \citep{Wang2025}. We examine this additional component separately in Section~\ref{sec:discussion}.

\subsection{Weight functions}
\label{subsec:weight_functions}

For the galaxy catalog, the weight function per unit comoving distance is
\begin{equation}
W_{g,i}(\chi)=\frac{H[z(\chi)]}{c}p_{g,i}[z(\chi)],
\label{eq:wg}
\end{equation}
where $p_{g,i}(z)$ is the normalized redshift distribution of the LRGs in redshift bin $i$, with $\int {\rm d}z\,p_{g,i}(z)=1$. We use the spectroscopically calibrated redshift distributions provided by \citet{Zhou2023}. Each distribution function is normalized and evaluated using one-dimensional linear interpolation, with the distribution set to zero outside the redshift range. We do not use cubic-spline interpolation because its behavior near and beyond the boundaries can produce artificial oscillations or unstable extrapolation. The functions $p_{g,i}(z)$ are fixed inputs, while $H(z)$ and the distance-redshift relation depend on the cosmological parameters to be fitted.

For CMB lensing, the source plane is the surface of last scattering. The corresponding convergence weight function is
\begin{equation}
W_\kappa(\chi)=\frac{3H_0^2\Omega_m}{2c^2}\chi[1+z(\chi)]\frac{\chi_\ast-\chi}{\chi_\ast},
\label{eq:wkappa}
\end{equation}
where $\chi_\ast$ is the comoving distance to the CMB last-scattering surface, for which we adopt $z_\ast=1089.8$ \citep{Lewis2006,Kilbinger2015,Sailer2025}. The source redshift $z_\ast$ is fixed, while $H_0$, $\Omega_m$, $\chi(z)$, and $\chi_\ast$ depend on the cosmological model under consideration.

The DM kernel at a foreground distance $\chi$ receives contributions only from FRBs located behind that distance. For the FRB sample associated with redshift bin $i$, we write
\begin{equation}
\begin{split}
W_{D,i}(\chi,\ell)=&\frac{H[z(\chi)]}{c}\frac{{\rm d}\langle{\rm DM}_{\rm diffuse}(z(\chi))\rangle}{{\rm d}z(\chi)} \\
&\times \int_{z(\chi)}^{z_{\rm max}}{\rm d}z_s\,p_{{\rm FRB},i}(z_s)B_{\rm FRB}(\ell),
\end{split}
\label{eq:wdm}
\end{equation}
where $p_{{\rm FRB},i}(z)$ is the normalized redshift distribution of the selected background FRBs. The integral over $p_{{\rm FRB},i}$ is the fraction of the sample lying behind the foreground electron distribution. The mean diffuse contribution follows the Macquart relation \citep{Macquart2020},
\begin{equation}
\begin{split}
\left\langle\mathrm{DM}_{\mathrm{diffuse}}(z)\right\rangle=&\frac{21 c \Omega_{b} H_{0}^{2}}{64 \pi H_{0} G m_{p}} \\
&\times \int_{0}^{z} \frac{f_{\mathrm{diffuse}}(1+z') \mathrm{d} z'}{\left[\Omega_{m}(1+z')^{3}+1-\Omega_{m}\right]^{1 / 2}},
\end{split}
\label{eq:macquart_relation}
\end{equation}
where $m_p$ is the proton mass, and the prefactor assumes fully ionized hydrogen and helium. The parameters $\Omega_m$, $\Omega_b$ and $H_0$ determine the mean electron column for a given baryon fraction, while $f_{\rm diffuse}$ scales the effective diffuse ionized component defined in Section~\ref{sec:introduction}. The distances $\chi(z)$ and $\chi_\ast$, the galaxy and CMB lensing weights, and the three-dimensional power spectra are evaluated at the sampled cosmology.

Finite FRB localization suppresses angular correlations on small scales. We model this effect with the Gaussian transfer function
\begin{equation}
B_{\rm FRB}(\ell)=\exp\left[-\frac{\ell^2}{2\ell_{\rm loc}^2}\right],
\label{eq:bfrb}
\end{equation}
following the treatment of \citet{Wang2025}.

We adopt $\ell_{\rm loc}=800$ as a representative effective localization scale. For the Gaussian response in Equation~(\ref{eq:bfrb}), $\ell_{\rm loc}=\sqrt{8\ln2}/\theta_{\rm FWHM}$, where $\theta_{\rm FWHM}$ is the full width at half maximum (FWHM) in radians. This choice corresponds to a Gaussian FWHM of approximately $10.1$ arcmin, close to the typical CHIME header-localization width described by \citet{RafieiRavandi2024} for Catalog 1. We use this approximate response for the present sample and assess its effect on the inferred amplitude in Section~\ref{sec:discussion}.

\begin{figure}[t!]
    \centering
    \includegraphics[width=\columnwidth]{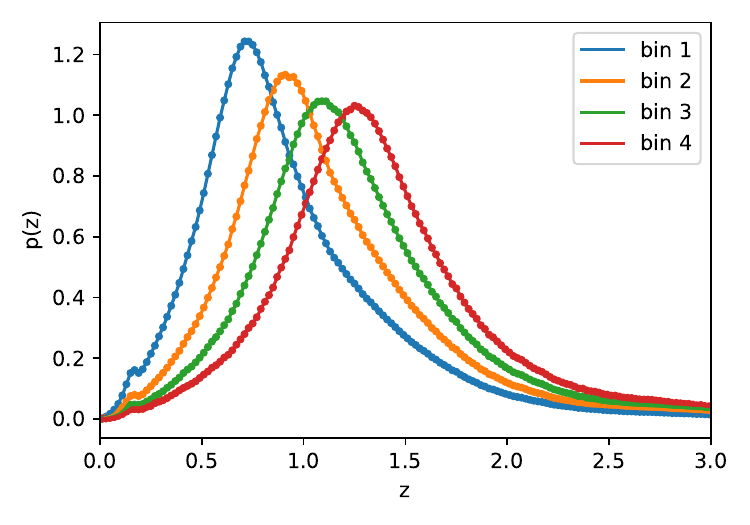}
    \caption{The normalized FRB redshift distributions for the four selected background samples. The distributions are derived by stacking the full posterior samples obtained with the pseudo-redshift method and interpolating the resulting histograms. The first three samples are used in the fiducial analysis.}
    \label{fig:redshift}
\end{figure}

We construct $p_{{\rm FRB},i}(z)$ separately for each selected FRB sample. For every FRB, we use the pseudo-redshift method to generate a large set of Markov chain Monte Carlo (MCMC) samples from its redshift posterior, which is further explained in \citet{Zhai2026}. We evaluate each source's full posterior on a redshift grid and normalize it to unit integral before stacking the selected sources with equal weight. A one-dimensional linear interpolation is used on this stacked distribution to give $p_{{\rm FRB},i}(z)$ in Equation~(\ref{eq:wdm}). This procedure retains the combined redshift uncertainty of the selected FRBs, including probability below the selection threshold. The resulting FRB redshift distributions are shown in Fig.~\ref{fig:redshift}, and we examine a common shift of these distributions in Section~\ref{subsec:consistency}.

\subsection{Three-dimensional power spectra}
\label{subsec:three_dimensional_power_spectra}

On sufficiently large scales, galaxy clustering is often described using a linear bias, such that $P_{gg}=b_g^2P_{mm}$ and $P_{gm}=b_gP_{mm}$. Previous analyses have modeled $b_g$ as a constant within each redshift bin or included perturbative scale dependence \citep{Sailer2025}. These approaches are suitable on large and quasi-linear scales, but become less reliable as the one-halo contribution and the scale-dependent effect become important. For the DM-galaxy spectrum, \citet{Wang2025} instead introduced a phenomenological exponential cutoff. Although this model captures a possible loss of small-scale power, its cutoff can be sharper than that expected from physical feedback profiles. We therefore model the galaxy field with a halo occupation distribution (HOD), following recent FRB 3$\times$2-point studies \citep{Sharma2026}.

We adopt the five-parameter Zheng07 HOD model, which separates the mean occupation of central and satellite galaxies \citep{Zheng2007,Yuan2024}. The parameters are $M_{\rm cut}$, $M_1$, $\sigma$, $\alpha$ and $\kappa$. $M_{\rm cut}$ sets the characteristic minimum halo mass for central LRGs, while $\sigma$ controls the width of the central-occupation transition. $M_1$ sets the characteristic mass scale for satellite occupation, $\alpha$ determines its high-mass power-law slope, and $\kappa M_{\rm cut}$ is the minimum halo mass at which satellites can appear.

We allow $\log_{10}M_{\rm cut}$ and $\log_{10}M_1$ to vary independently within each redshift bin. This introduces six HOD parameters, $(\log_{10}M_{\rm cut}^{1},\allowbreak \log_{10}M_1^{1},\allowbreak \log_{10}M_{\rm cut}^{2},\allowbreak \log_{10}M_1^{2},\allowbreak \log_{10}M_{\rm cut}^{3},\allowbreak \log_{10}M_1^{3})$. The remaining shape parameters are fixed to the results of \citet{Yuan2024}: $(\sigma,\alpha,\kappa)=(0.19,1.20,0.65)$ in the first bin and $(0.17,1.07,0.55)$ in the second and third bins. \citet{Yuan2024} found degeneracies between $M_{\rm cut}$ and $\sigma$, and between $M_{\rm cut}$ and $M_1$. Allowing all five parameters to vary in every bin would introduce 15 HOD parameters and leave several combinations weakly constrained due to degeneracies. Moreover, \citet{Yuan2024} used the DESI main LRG sample, while we use the extended LRG sample. Varying the two characteristic mass scales in every bin allows the principal differences in halo occupation to be determined by the extended sample without introducing too many parameters.

We calculate $P_{gg}$ and $P_{gm}$ with the halo-model implementation in \texttt{pyccl} \citep{Chisari2019}. Both spectra contain one- and two-halo contributions, $P_{XY}(k,z)=P_{XY}^{\rm 1h}(k,z)+P_{XY}^{\rm 2h}(k,z)$. For the galaxy auto-spectrum, the one-halo term uses the standard HOD second moment for distinct galaxy pairs, including central-satellite and satellite-satellite pairs. Galaxy self-pairs are excluded, consistently with the shot-noise subtraction in the measured spectrum. The galaxy-matter spectrum instead correlates the mean HOD profile with the halo matter profile. We define halo masses as $M_{200{\rm c}}$, enclosed within a radius whose mean density is 200 times the critical density. We use the Tinker08 halo mass function and Tinker10 halo bias \citep{Tinker2008,Tinker2010}. Matter and satellite galaxies follow Navarro-Frenk-White (NFW) profiles \citep{Navarro1997}, with the concentration-mass relation of \citet{Duffy2008}. These ingredients provide a commonly used galaxy-halo model for both $P_{gg}$ and $P_{gm}$.

For the galaxy-electron spectrum, we combine the HOD galaxy profile with the Schneider19 feedback profile implemented in \texttt{BaryonForge} \citep{Schneider2019,Anbajagane2024}. The satellite component of the galaxy profile follows the NFW distribution described above, while the electron profile is assumed to trace the ionized gas. The gas density profile is divided by the mean cosmic baryon density to set the normalization of the electron template. The halo integrals retain the Schneider19 gas mass fractions, obtained by subtracting the stellar fraction from the cosmic baryon fraction. The fitted $f_{\rm diffuse}$ in Equation~(\ref{eq:macquart_relation}) therefore scales the projected DM amplitude as an effective diffuse fraction within the adopted baryon partition and normalization convention. The pseudo-redshift posteriors are precomputed with a fixed $f_{\rm diffuse}=0.84$, following the conventional value \citep{Shull2012}. We retain these inputs and the gas mass-fraction prescription because re-inferring redshifts or recalibrating the halo normalization at every MCMC step is computationally prohibitive, while the broad single-source posteriors vary little with the assumed fraction. We include both halo terms, with large-scale damping of the one-halo contribution,
\begin{equation}
P_{ge}(k,z)=P_{ge}^{\rm 2h}(k,z)+\frac{k^4}{k^4+k_\ast^4}P_{ge}^{\rm 1h}(k,z).
\label{eq:pge_halo}
\end{equation}
We adopt this damping form following \citet{Mead2021}, with $k_\ast=0.01\ {\rm Mpc}^{-1}$ in our calculation. This foreground electron term is distinct from the additional host-associated contribution considered in Section~\ref{sec:discussion}.

We fix the feedback profile parameters to the fiducial Schneider19 values, including $M_c=10^{14}\,h^{-1}M_\odot$ and $\theta_{\rm ej}=4$, rather than treating them as free parameters. We check their effect by changing $M_c$ to $10^{12}\,M_\odot$ or $\theta_{\rm ej}$ to 2, one at a time. The largest changes in a DM-galaxy bandpower are 0.047 and 0.060 times its measurement uncertainty, respectively, consistent with the weak feedback sensitivity at $\ell\lesssim800$ found by \citet{Sharma2026}. Compared with the lower-redshift galaxies used by \citet{Wang2025}, the LRG sample takes a fixed physical feedback scale to larger multipoles through $\ell\simeq k\chi(z)$. The adopted scales therefore provide little information on the detailed feedback profile. Conversely, the scales used to measure $f_{\rm diffuse}$ are insensitive to these feedback parameters, reducing the dependence on different feedback models.

\section{Parameter inference}
\label{sec:inference}

\subsection{Joint \texorpdfstring{3$\times$2-point}{3x2-point} likelihood}
\label{subsec:three_by_two}

We jointly fit the galaxy auto-power spectrum, the galaxy-CMB lensing cross-power spectrum, and the DM-galaxy cross-power spectrum in the first three redshift bins. These spectra depend differently on the galaxy-halo connection, the matter distribution, and the electron density field. Therefore, their combination allows the galaxy and cosmological parameters within $C_\ell^{Dg}$ to be constrained internally rather than being fixed by an external galaxy-bias model.

The galaxy auto-spectrum alone contains substantial information about the HOD, but it does not determine all aspects of the galaxy occupation independently. In particular, changes in the central-galaxy mass threshold can be partly compensated by changes in the satellite occupation, producing degeneracies among $M_{\rm cut}$, $M_1$, and the other HOD shape parameters \citep{Yuan2024}. In our model, fixing $(\sigma,\alpha,\kappa)$ reduces these degeneracies, but the two characteristic mass scales in each bin remain correlated. The galaxy-lensing cross-spectrum provides complementary information because it measures the relation between the galaxy population and the underlying matter field, rather than correlating two copies of the same galaxy sample. Jointly fitting $C_\ell^{gg}$ and $C_\ell^{g\kappa}$ therefore reduces degeneracies between galaxy occupation and the amplitude of matter clustering, improving the calibration of the HOD parameters.

Galaxies and CMB lensing also have different sensitivities to observational systematics. The extensive tests of \citet{Sailer2025} demonstrate the importance of controlling effects such as target selection, extinction, stellar density, and imaging depth in the DESI LRG sample. These effects are present only in the galaxy catalog and do not correlate with the independently reconstructed CMB lensing field. The galaxy-lensing cross-spectrum is therefore less sensitive to such contaminants and provides a useful consistency check on the clustering signal.

On the other hand, the DM-galaxy cross-spectrum is particularly useful for measuring diffuse ionized gas. It selects the part of the FRB DM associated with foreground large-scale structure and suppresses contributions that are uncorrelated with the galaxy field, including much of the stochastic host and local DM \citep{Wang2022,Wang2025}. The high number density and tomographic information of the galaxy sample further provide a densely sampled foreground tracer despite the small number of FRBs. Forecasts have shown that combining galaxy and FRB statistics can substantially reduce degeneracies between galaxy occupation, cosmology, and the electron distribution \citep{Sharma2026}. However, $C_\ell^{Dg}$ inherits a dependence on the HOD because the galaxies are intrinsically biased tracers of the foreground density field. In the joint fit, $C_\ell^{gg}$ and $C_\ell^{g\kappa}$ calibrate this dependence, allowing $C_\ell^{Dg}$ to be interpreted primarily in terms of $f_{\rm diffuse}$ after marginalization over the HOD parameters.

As discussed in Section~\ref{sec:theory}, we fix the Schneider19 feedback profile parameters in the fiducial analysis. After the HOD is calibrated by the two galaxy statistics, the main remaining degeneracies of $f_{\rm diffuse}$ are with the cosmological parameters. These parameters are fitted jointly with additional geometric information supplied by BAO measurements and a BBN prior on the physical baryon density.

\subsection{BAO data and the baryon-density prior}
\label{subsec:external_constraints}

We include the Gaussian BAO data and covariance matrix from the DESI Data Release 2 analysis of \citet{Karim2025}. Depending on the tracer and redshift, the data vector contains measurements of $D_M(z)/r_d$, $D_H(z)/r_d$, or $D_V(z)/r_d$, where $r_d$ is the comoving sound horizon at the baryon drag epoch. For a spatially flat cosmology, the theoretical distances are
\begin{equation}
\begin{split}
D_M(z)&=\chi(z),\quad D_H(z)=\frac{c}{H(z)}, \\
D_V(z)&=\left[zD_M^2(z)D_H(z)\right]^{1/3}.
\end{split}
\label{eq:bao_distances}
\end{equation}
The BAO contribution to the likelihood is evaluated using the full covariance supplied with the measurements,
\begin{equation}
\begin{split}
\chi^2_{\rm BAO}=&\left(\textbf{v}_{\rm BAO}^{\rm obs}-\textbf{v}_{\rm BAO}^{\rm th}\right)^{\mathsf T}\mathbf{C}_{\rm BAO}^{-1} \\
&\times\left(\textbf{v}_{\rm BAO}^{\rm obs}-\textbf{v}_{\rm BAO}^{\rm th}\right).
\end{split}
\label{eq:chi2_bao}
\end{equation}

To avoid evaluating a Boltzmann solver at every MCMC step, we calculate the drag-epoch sound horizon using the fitting function of \citet{Aubourg2015},
\begin{equation}
r_d=\frac{55.154\,\exp[-72.3(\omega_\nu+0.0006)^2]}{\omega_{cb}^{0.25351}\omega_b^{0.12807}}\ {\rm Mpc},
\label{eq:rd_aubourg}
\end{equation}
where $\omega_b=\Omega_bh^2$, $\omega_{cb}=\Omega_mh^2-\omega_\nu$, and $\omega_\nu=\Omega_\nu h^2$. We fix $\omega_\nu=0.06/93.14$, corresponding to a summed neutrino mass of $0.06\,{\rm eV}$ through the standard relation between the neutrino mass and physical density \citep{Lesgourgues2006}. The BAO likelihood primarily constrains $\Omega_m$ and the combination of $h$ and $r_d$.

We combine the BAO likelihood with a Gaussian prior on the physical baryon density $\Omega_bh^2$, motivated by primordial-abundance constraints \citep{Cooke2018}. The prior used in our likelihood is
\begin{equation}
\chi^2_{\rm BBN}=\left(\frac{\Omega_bh^2-0.02239}{0.00014}\right)^2.
\label{eq:chi2_bbn}
\end{equation}
Together, BAO and this BBN prior constrain $(\Omega_m,h,\Omega_bh^2)$ and reduce cosmological degeneracies in the joint inference of $f_{\rm diffuse}$. They do not directly constrain $\sigma_8$, because BAO is a geometric measurement and the BBN prior depends only on the physical baryon density. The constraint on $\sigma_8$ is instead provided by the amplitudes of the three angular power spectra, particularly the combination of $C_\ell^{gg}$ and $C_\ell^{g\kappa}$.

\subsection{MCMC likelihood and priors}
\label{subsec:mcmc}

We sample the posterior using the MCMC sampler implemented in \texttt{emcee} \citep{ForemanMackey2013}. The parameter vector contains 11 free parameters,
\begin{equation}
\begin{split}
\boldsymbol{\theta}=\big(&\log_{10}M_{\rm cut}^{1},\log_{10}M_{1}^{1},\log_{10}M_{\rm cut}^{2},\log_{10}M_{1}^{2}, \\
&\log_{10}M_{\rm cut}^{3},\log_{10}M_{1}^{3},\sigma_8,\Omega_m, \\
&\Omega_bh^2,h,f_{\rm diffuse}\big).
\end{split}
\label{eq:parameter_vector}
\end{equation}
The priors used in the fiducial analysis are summarized in Table~\ref{tab:parameter_priors}.

\begin{table}[t!]
\centering
\caption{Free parameters used in the fiducial MCMC analysis together with their priors, marginalized medians, and central 68\% posterior intervals. The index $i$ denotes the LRG redshift bin. The units of $M_{\rm cut}$ and $M_{1}$ are $M_{\odot}$.}
\label{tab:parameter_priors}
\begin{tabular}{lll}
\hline
Parameter & Prior & Posterior \\
\hline
$\log_{10}M_{\rm cut}^{1}$ & $\mathcal{U}(11,14)$ & $12.564^{+0.037}_{-0.039}$\\
$\log_{10}M_{1}^{1}$ & $\mathcal{U}(12,15)$ & $13.526^{+0.052}_{-0.054}$\\
$\log_{10}M_{\rm cut}^{2}$ & $\mathcal{U}(11,14)$ & $12.650^{+0.041}_{-0.043}$\\
$\log_{10}M_{1}^{2}$ & $\mathcal{U}(12,15)$ & $13.442^{+0.071}_{-0.075}$\\
$\log_{10}M_{\rm cut}^{3}$ & $\mathcal{U}(11,14)$ & $12.568^{+0.052}_{-0.056}$\\
$\log_{10}M_{1}^{3}$ & $\mathcal{U}(12,15)$ & $13.208^{+0.094}_{-0.098}$\\
$\sigma_8$ & $\mathcal{U}(0.4,1.2)$ & $0.804^{+0.028}_{-0.027}$\\
$\Omega_m$ & $\mathcal{U}(0.2,0.4)$ & $0.3099^{+0.0054}_{-0.0054}$\\
$\Omega_bh^2$ & $\mathcal{N}(0.02239,0.00014^2)$ & $0.02239^{+0.00014}_{-0.00014}$\\
$h$ & $\mathcal{U}(0.4,0.9)$ & $0.6909^{+0.0038}_{-0.0037}$\\
$f_{\rm diffuse}$ & $\mathcal{U}(-10,10)$ & $0.614^{+0.423}_{-0.420}$\\
\hline
\end{tabular}
\end{table}

We sample $f_{\rm diffuse}$ over $-10<f_{\rm diffuse}<10$, treating it as a statistical amplitude of the DM signal. The statistical uncertainty is broad enough for the posterior to extend beyond the physical interval $0\leq f_{\rm diffuse}\leq1$. The wide prior allows us to characterize this uncertainty before imposing the physical boundaries. We also apply the physical prior $\mathcal{U}(0,1)$ to the joint posterior and report its effect on the inferred fraction in Section~\ref{sec:result}.

The total likelihood is written as
\begin{equation}
-2\ln\mathcal{L}(\boldsymbol{\theta})=\chi^2_{\rm tot}(\boldsymbol{\theta})=\chi^2_{\rm 3\times2}+\chi^2_{\rm BAO}+\chi^2_{\rm BBN},
\label{eq:chi2_total}
\end{equation}
where
\begin{equation}
\chi^2_{\rm 3\times2}=\Delta\mathbf{v}^{\mathsf T}\mathbf{C}_{\rm 3\times2}^{-1}\Delta\mathbf{v},\qquad \Delta\mathbf{v}=\mathbf{v}^{\rm obs}-\mathbf{v}^{\rm th}(\boldsymbol{\theta}).
\label{eq:chi2_bandpowers}
\end{equation}
The vector $\mathbf{v}$ contains the 14 bandpowers of $Dg$, $gg$, and $g\kappa$ in that order for each of the three redshift bins. The matrix $\mathbf{C}_{\rm 3\times2}$ is their full $126\times126$ covariance described in Section~\ref{sec:measurement}. We evaluate the quadratic form using a Cholesky factorization of the corresponding correlation matrix.

The $gg$ and $g\kappa$ predictions depend on the two HOD parameters in the corresponding redshift bin and on $(\sigma_8,\Omega_m,\Omega_bh^2,h)$, but not on $f_{\rm diffuse}$. The $Dg$ prediction depends on the same HOD and cosmological parameters and is proportional to $f_{\rm diffuse}$. The BAO term depends on $(\Omega_m,\Omega_bh^2,h)$, while the BBN term depends only on $\Omega_bh^2$. The HOD shape parameters $(\sigma,\alpha,\kappa)$ are fixed separately in each bin to the values given in Section~\ref{subsec:three_dimensional_power_spectra}. We also fix $n_s=0.9665$, the FRB localization scale $\ell_{\rm loc}=800$, the galaxy and FRB redshift distributions, and all Schneider19 feedback parameters. The fiducial model does not include a free host-associated DM contribution.

We use 128 walkers and run the fiducial chain for 6000 steps, discarding the first 600 steps. The mean acceptance fraction is 0.380. The estimated integrated autocorrelation times range from 112 to 139 steps, corresponding to nominal effective sample sizes of approximately 5000 to 6200. For $f_{\rm diffuse}$, these values are 114 steps and 6050, respectively. We report marginalized medians and central 68\% posterior intervals from the retained samples.

We assess the stability of these summaries by comparing the two halves of the retained chain, varying the discarded interval from 600 to 2000 steps, and estimating Monte Carlo errors with consecutive time blocks containing all walkers. Across all parameters, the difference between the two half-chain medians is at most 5.8\% of the posterior 68\% half-width. Changing the discarded interval shifts the 16th, 50th, and 84th percentiles by at most 2.3\% of the same scale. The Monte Carlo standard error of the $f_{\rm diffuse}$ median is 0.0056 to 0.0063, compared with a posterior half-width of 0.421. Across all parameters and these three percentiles, the largest Monte Carlo error is 2.6\% of the corresponding half-width. The autocorrelation times change by up to 8.9\% when the retained window grows from 4400 to 5400 steps and have yet to reach a full plateau. These diagnostics describe the numerical precision within a single ensemble. The posterior summaries are already stable after 2000 steps, as confirmed by comparison with the 6000-step chain. We therefore use 2000 steps with the first 600 discarded for the redshift-shift and data-removal comparison tests presented below.

\section{Results}
\label{sec:result}
\begin{figure*}[tp!]
    \centering
    \includegraphics[width=0.78\textwidth]{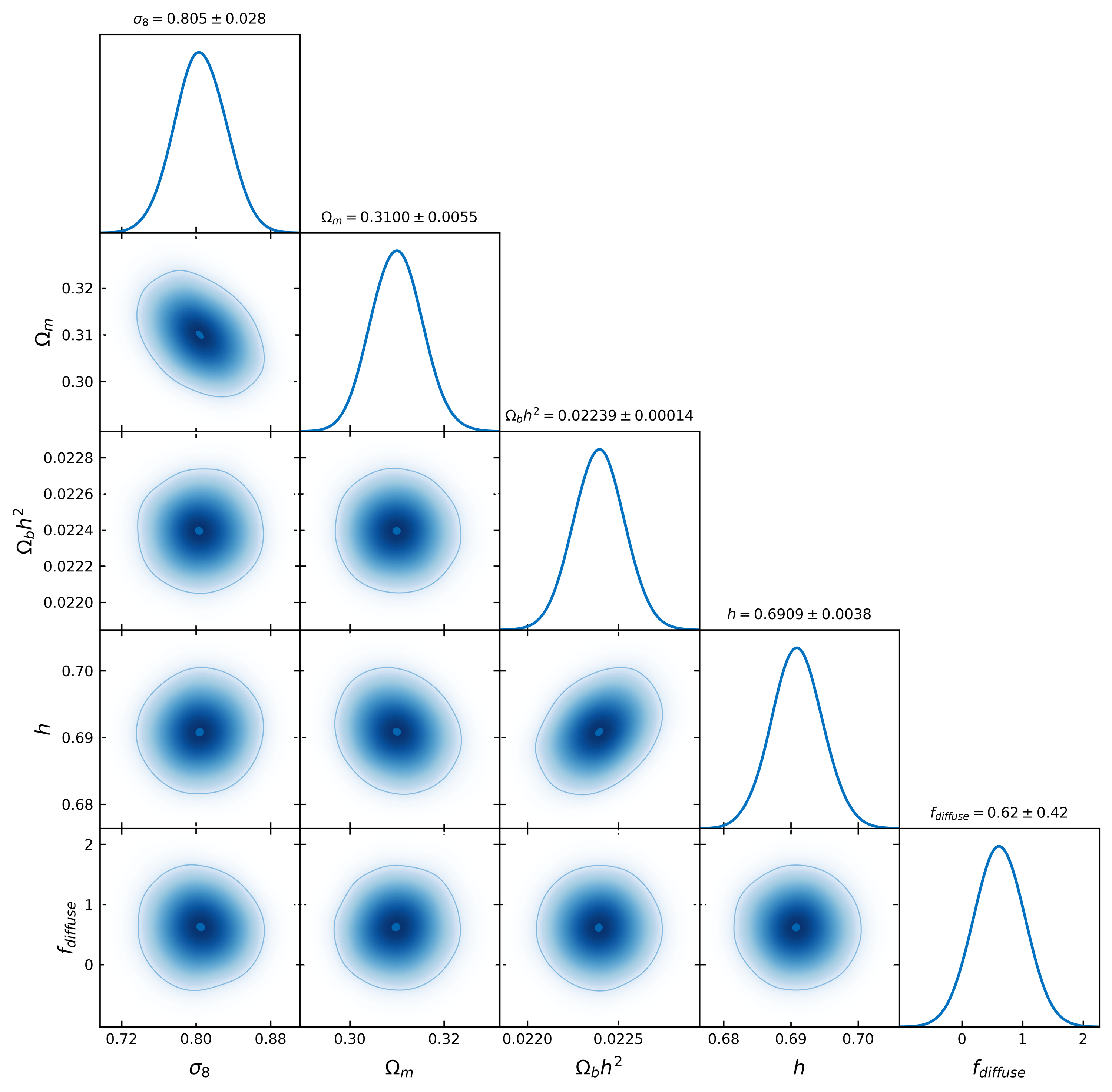}
    \caption{The corner plot that only includes the posteriors for a subset of the parameters in the fiducial inference. Cosmological parameters ($\sigma_8,\Omega_m,\Omega_bh^2,h$) and $f_{\rm diffuse}$ are included, while HOD parameters are not shown in this figure. Complete posteriors are shown in Fig.~\ref{fig:full_corner} in Appendix~\ref{sec:appendix_a}.}
    \label{fig:main_corner}
\end{figure*}

\subsection{Parameter constraints}

The marginalized constraints on all 11 free parameters are summarized in Table~\ref{tab:parameter_priors}. Fig.~\ref{fig:main_corner} shows the joint posterior distributions of the four cosmological parameters and $f_{\rm diffuse}$, which are the parameters most relevant to the main scientific result. The HOD parameters are omitted from this figure for clarity, because including all 11 parameters makes the individual posterior panels too small to read. The complete corner plot, including the six HOD parameters, is provided in Fig.~\ref{fig:full_corner} of Appendix~\ref{sec:appendix_a}.

The cosmological constraints are $\sigma_8=0.804^{+0.028}_{-0.027}$, $\Omega_m=0.3099\pm0.0054$, $\Omega_bh^2=0.02239\pm0.00014$, and $h=0.6909^{+0.0038}_{-0.0037}$. As expected, the tight constraints on $\Omega_m$ and $h$ are primarily supplied by the BAO measurements, while the posterior of $\Omega_bh^2$ closely follows the adopted BBN prior. The three power spectra provide the main sensitivity to $\sigma_8$ and the HOD parameters. The inferred central-galaxy mass thresholds are similar in the three redshift bins, with $\log_{10}M_{\rm cut}$ between approximately $12.56$ and $12.65$, while the characteristic satellite mass decreases from $\log_{10}M_1=13.526^{+0.052}_{-0.054}$ in the first bin to $13.208^{+0.094}_{-0.098}$ in the third bin. All HOD posteriors lie well within their adopted prior ranges.

Our main result is
\begin{equation}
f_{\rm diffuse}=0.614^{+0.423}_{-0.420}.
\label{eq:figm_constraint}
\end{equation}
The posterior is broad but centered at a reasonable value. Its width is primarily set by the statistical precision of the current DM-galaxy cross-correlation. The three background samples contain only a limited number of FRBs, while variations in the host and local DM contributions introduce substantial sightline-to-sightline scatter even though their uncorrelated contributions are largely suppressed by cross-correlation with foreground galaxies. The finite CHIME localization precision further reduces the available small-scale information. Our adopted multipole range and three-bin selection also limit the number of modes and FRBs entering the analysis.

Our central value lies below the estimate of $f_{\rm diffuse}\simeq0.84$ from the low-redshift baryon census of \citet{Shull2012} and the total diffuse fraction $f_d=0.94\pm0.05$ favored by the localized-FRB analysis of \citet{Connor2025}, while the broad uncertainty overlaps both estimates. For comparison, \citet{Khrykin2024} inferred an IGM fraction $f_{\rm IGM}=0.59^{+0.11}_{-0.10}$. These studies use different data sets, gas models, and component definitions. Larger FRB samples with improved localization will enable more precise comparisons among these approaches.

\begin{figure}[t!]
    \centering
    \includegraphics[width=\columnwidth]{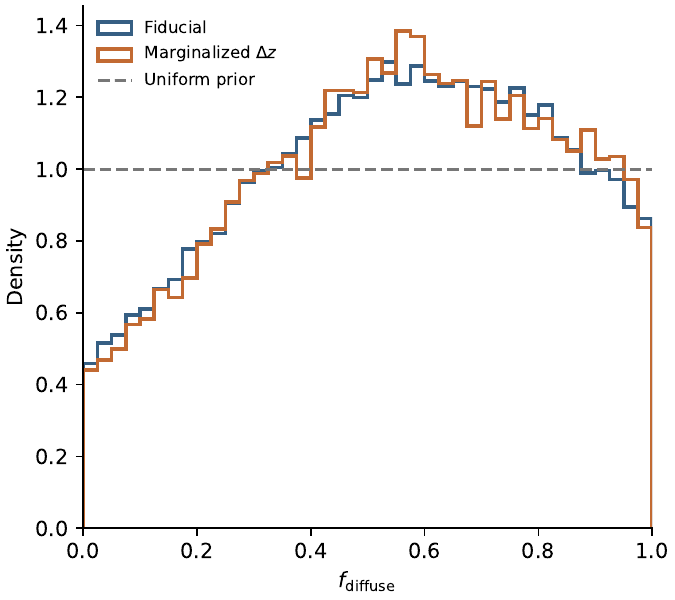}
    \caption{Posterior densities of $f_{\rm diffuse}$ with the physical prior $\mathcal{U}(0,1)$. The fiducial result and the result marginalized over a common FRB redshift shift are shown together with the uniform prior. The distributions are obtained by restricting and renormalizing the corresponding joint posteriors.}
    \label{fig:physical_prior}
\end{figure}

We also evaluate the dependence on the physical prior by restricting the same joint posterior to $0<f_{\rm diffuse}<1$ and renormalizing it. This gives $f_{\rm diffuse}=0.556^{+0.279}_{-0.308}$ for the fiducial analysis and $0.560^{+0.282}_{-0.304}$ after marginalizing over the redshift shift introduced in Section~\ref{subsec:consistency}. Fig.~\ref{fig:physical_prior} compares these posteriors with the uniform prior. Their 95th percentiles are 0.943 and 0.945, close to the prior value of 0.950. The physical boundaries therefore make an appreciable contribution to the inferred intervals and upper percentiles at the current measurement precision.

\subsection{Contributions of the different data sets}
\label{subsec:data_combinations}

We quantify the roles of CMB lensing and BAO by repeating the joint fit after removing each of them in turn. The first comparison uses $C_\ell^{gg}$, $C_\ell^{Dg}$, BAO, and BBN, while the second uses all three angular spectra and BBN. We keep the samples, source distributions, model, and priors fixed. For the fit without $C_\ell^{g\kappa}$, we use the corresponding 84-dimensional covariance submatrix, retaining its correlations across spectra and redshift bins. Each fit uses 128 walkers for 2000 steps with the first 600 discarded. The estimated autocorrelation times are 99 to 122 steps without CMB lensing and 77 to 97 steps without BAO, giving nominal effective sample sizes of about 1500 to 1800 and 1800 to 2300, respectively.

\begin{figure*}[tp!]
    \centering
    \includegraphics[width=0.76\textwidth]{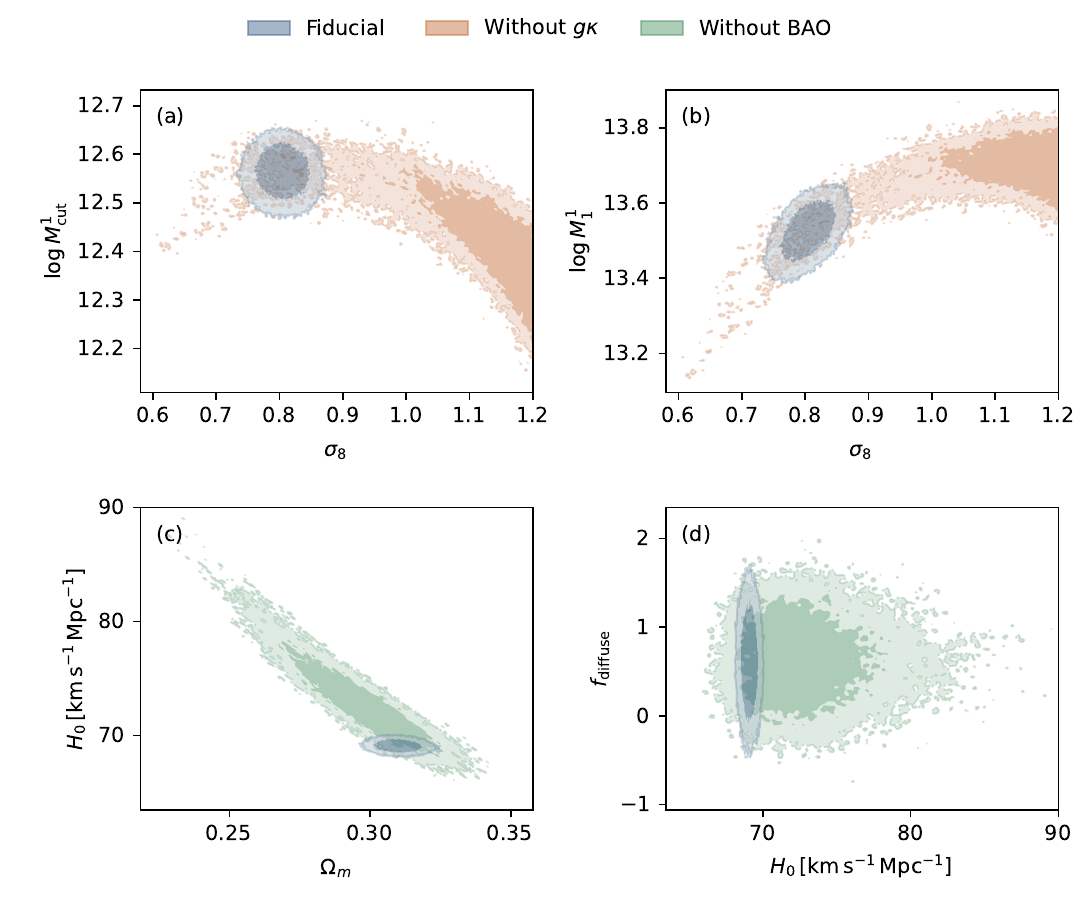}
    \caption{Joint posterior distributions illustrating the contributions of CMB lensing and BAO. The upper panels compare the fiducial fit with the fit excluding the galaxy-CMB lensing cross-spectrum in the $\sigma_8$ and HOD parameter planes. The lower panels compare the fiducial fit with the fit excluding BAO in the $\Omega_m$-$H_0$ and $H_0$-$f_{\rm diffuse}$ planes. Contours enclose 68\% and 95\% of the posterior probability.}
    \label{fig:data_combinations}
\end{figure*}

Fig.~\ref{fig:data_combinations} shows the resulting changes in the parameter degeneracies. Removing $C_\ell^{g\kappa}$ broadens the central 68\% interval of $\sigma_8$ by a factor of 4.50 and that of $\log_{10}M_{\rm cut}^{1}$ by a factor of 2.54. The posterior extends toward the upper prior boundary $\sigma_8=1.2$, together with changes in the HOD parameters. Removing BAO broadens the intervals of $\Omega_m$ and $h$ by factors of 3.33 and 8.38, respectively. As expected, CMB lensing and BAO substantially reduce the degeneracies between galaxy occupation and the matter clustering amplitude and between $\Omega_m$ and $H_0$, respectively. The corresponding diffuse fractions are $f_{\rm diffuse}=0.442^{+0.319}_{-0.294}$ without CMB lensing and $0.634^{+0.427}_{-0.432}$ without BAO. The width of $f_{\rm diffuse}$ is nearly unchanged in the latter case, while BAO supplies a much tighter external calibration of $H_0$.

\subsection{Consistency tests}
\label{subsec:consistency}

\begin{figure}[t!]
    \centering
    \includegraphics[width=\columnwidth]{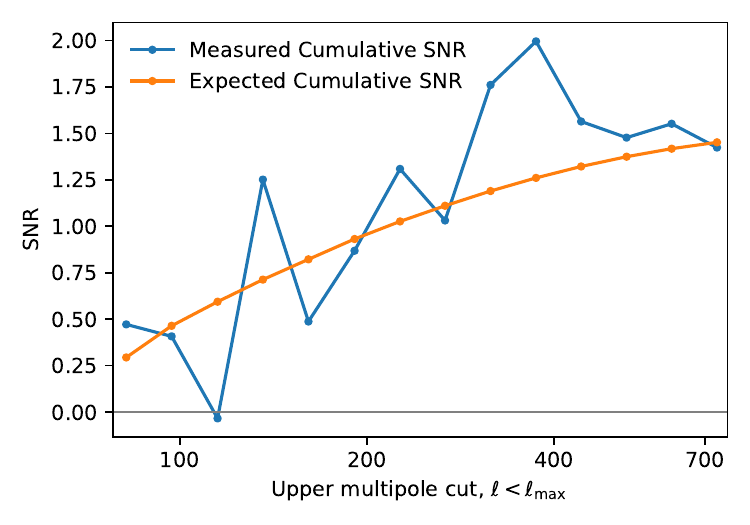}
    \caption{Cumulative SNR of the DM-galaxy cross-spectrum, combining the three redshift bins with their cross-bin covariance. The measured curve gives the signed amplitude SNR for a fixed template at the fiducial posterior medians. The expected curve uses the same template and the fiducial median $f_{\rm diffuse}$. The horizontal coordinate is the upper edge of the last included multipole bin.}
    \label{fig:cumulative_snr}
\end{figure}

To quantify the information in the DM-galaxy measurement, we calculate its cumulative signal-to-noise ratio (SNR) using the 42-dimensional $Dg$ data vector and the corresponding covariance submatrix, including correlations between redshift bins. We fit an amplitude $A$ to a fixed unit-$f_{\rm diffuse}$ template $\mathbf{t}$, with the HOD and cosmological parameters set to their fiducial posterior medians. For a data vector $\mathbf{d}$ and covariance $\mathbf{C}_{Dg}$, the amplitude and its uncertainty are
\begin{equation}
\widehat{A}=\frac{\mathbf{t}^{\mathsf T}\mathbf{C}_{Dg}^{-1}\mathbf{d}}{\mathbf{t}^{\mathsf T}\mathbf{C}_{Dg}^{-1}\mathbf{t}},\qquad
\sigma_A=\left(\mathbf{t}^{\mathsf T}\mathbf{C}_{Dg}^{-1}\mathbf{t}\right)^{-1/2}.
\label{eq:amplitude_snr}
\end{equation}
At each cumulative point, we include all three redshift bins up to the same maximum multipole. Over the full range, we obtain $\widehat{A}=0.602\pm0.423$, giving a measured amplitude SNR of $\widehat{A}/\sigma_A=1.42$. The expected SNR for the fiducial median signal is $f_{\rm diffuse}/\sigma_A=1.45$. Fig.~\ref{fig:cumulative_snr} shows both quantities as a function of the maximum multipole. This modest SNR accounts for the broad diffuse-fraction posterior in the joint analysis.

\begin{figure*}[tp!]
    \centering
    \includegraphics[width=0.76\textwidth]{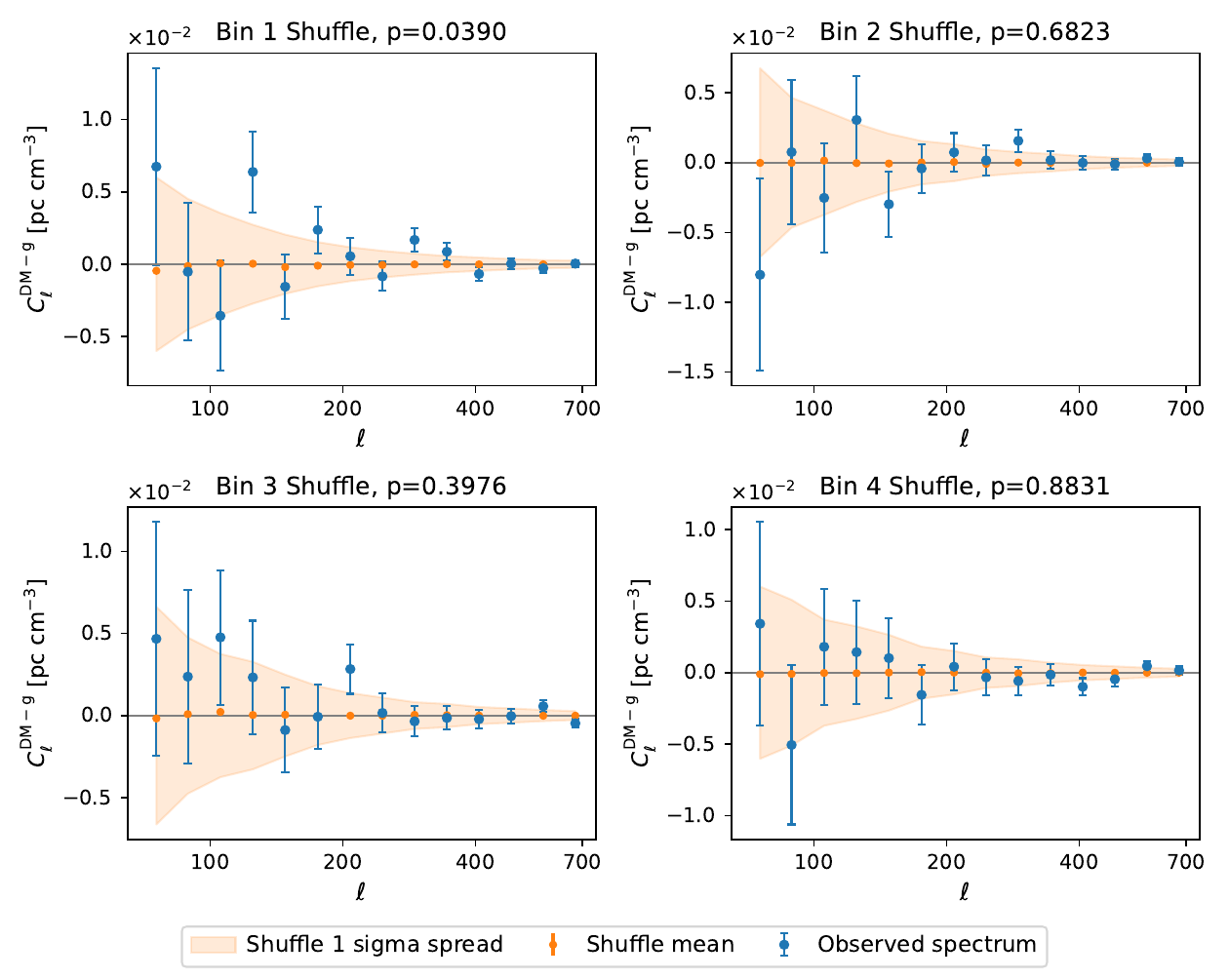}
    \caption{DM-shuffle tests for the four galaxy-FRB pairs. Blue points show the observed sample-centered DM-galaxy spectra with Gaussian covariance errors. Orange points show the means of 1000 permutations of the same centered DMs among the fixed FRB positions, with Monte Carlo errors on the means. The shaded bands show the $1\sigma$ scatter of individual permutations. The fourth pair is a supplementary check. The probabilities in the panels refer to the observed-spectrum quadratic statistic under the conditional permutation distribution.}
    \label{fig:shuffle}
\end{figure*}

We then test the association between the FRB DM overdensity and galaxy positions using 1000 random DM permutations within each background sample. The FRB positions, membership, weights, and centered DM values are kept fixed, while the assignment of DMs to positions is randomized. The conditional expectation of each shuffled spectrum is zero. Fig.~\ref{fig:shuffle} compares the observed spectra with the shuffled means and the scatter of individual permutations for all four galaxy-FRB pairs. The absolute shuffled means are below $0.11$ times the standard deviation of a single permutation in every retained multipole bin. The observed-spectrum tail probabilities are $0.039$, $0.682$, $0.398$, and $0.883$ for the four samples. The relatively high tail probability of the fourth bin is consistent with our exclusion of this bin.

To check the sensitivity to the CMB lensing reconstruction, we repeat the measurements, covariance calculation, and joint fit with the PR4 \texttt{2018like} minimum-variance reconstruction and its supplied mean field and mask\footnote{\href{https://github.com/carronj/planck_PR4_lensing/releases/tag/Data}{Planck PR4 lensing data}} \citep{Carron2022}. This product is distinct from the fiducial PR3 tSZ-deprojected reconstruction. With the same fixed $\ell_{\rm loc}=800$, 128 walkers, 1000 steps, and the first 600 discarded, the test yields $f_{\rm diffuse}=0.609^{+0.431}_{-0.415}$. Its estimated autocorrelation times are 32 to 34 steps, giving nominal effective sample sizes of about 1500 to 1600 in the shorter retained segment. The two lensing products give closely matching diffuse-fraction posteriors despite their differences in reconstruction and foreground treatment.

\begin{figure*}[tp!]
    \centering
    \includegraphics[width=0.88\textwidth]{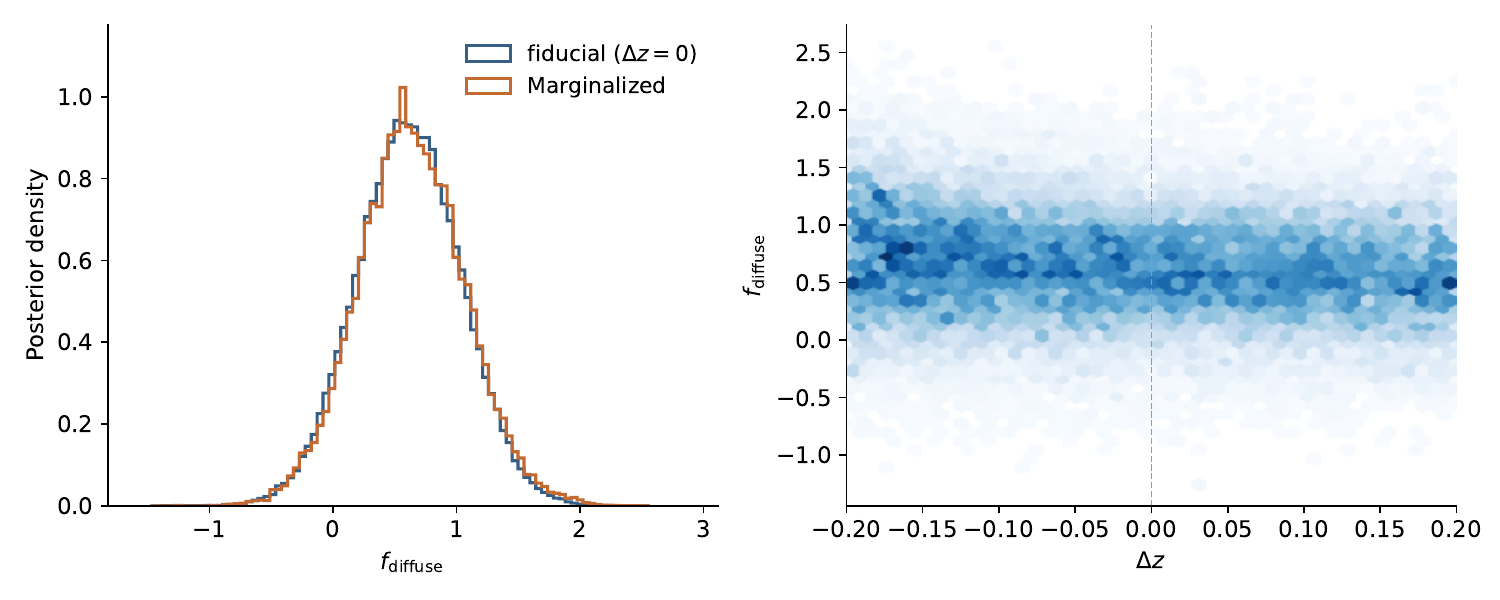}
    \caption{Sensitivity to a common shift of the FRB source redshift distributions. Left: the $f_{\rm diffuse}$ posteriors for the fiducial model with $\Delta z=0$ and after marginalizing over $\Delta z\sim\mathcal{U}(-0.2,0.2)$. Right: the joint posterior of $f_{\rm diffuse}$ and $\Delta z$ in the 12-parameter fit. All 11 fiducial parameters are varied in the shifted analysis.}
    \label{fig:redshift_shift}
\end{figure*}

We next assess the sensitivity to the FRB redshift distribution by introducing a common shift, $\Delta z$, for all four selected samples. We define $p_{{\rm FRB},i}(z\mid\Delta z)\propto p_{{\rm FRB},i}(z-\Delta z)$ for $z\geq0$, remove probability shifted below zero, and normalize each distribution again. The sample membership remains fixed. We adopt $\Delta z\sim\mathcal{U}(-0.2,0.2)$ and sample it jointly with the 11 fiducial parameters using 128 walkers for 2000 steps, discarding the first 600. The estimated autocorrelation times are 82 to 96 steps, corresponding to nominal effective sample sizes of approximately 1900 to 2200. Marginalizing over this shift gives $f_{\rm diffuse}=0.627^{+0.439}_{-0.412}$, with a median change of 0.013 and a 68\% interval width within 1\% of the fiducial result. The posterior $\Delta z=-0.021^{+0.148}_{-0.128}$ remains close to the adopted prior scale. Fig.~\ref{fig:redshift_shift} shows the diffuse-fraction comparison and the joint posterior with $\Delta z$. This test shows that the inferred diffuse amplitude is stable under the adopted common shift.

\section{Discussion and conclusion}
\label{sec:discussion}

The inferred diffuse amplitude has some sensitivity to the adopted localization scale. Holding the HOD and cosmological parameters fixed at the medians of the initial 2000-step fiducial run, we obtain conditional estimates $f_{\rm diffuse}\simeq0.73\pm0.47$ and $0.58\pm0.41$ for $\ell_{\rm loc}=500$ and 1000, respectively. A larger $\ell_{\rm loc}$ produces less angular suppression and therefore requires a lower electron amplitude. These estimates quantify the localization response at a common reference point.

We also extend the fiducial model to include a host-associated contribution. This component differs from the foreground electron contribution in Equation~(\ref{eq:cl_dg_theory}). The latter arises from free electrons integrated along the line of sight to background FRBs, whereas the host-associated term correlates the DM at the FRB redshift with galaxies tracing the same local structure. For the $i$th redshift bin, we model this contribution as
\begin{equation}
\begin{split}
C_{\ell,i}^{\rm host}=&\,B_{\rm FRB}(\ell)\int {\rm d}z\,\frac{H(z)}{c\chi^2(z)}p_{g,i}(z)p_{{\rm FRB},i}(z) \\
&\times \Delta{\rm DM}_{{\rm local},i}(z)P_{fg}\left(k=\frac{\ell+1/2}{\chi(z)},z\right),
\end{split}
\label{eq:cl_host}
\end{equation}
where $p_{{\rm FRB},i}(z)$ is the stacked redshift distribution of the selected FRBs and $P_{fg}$ is the three-dimensional cross-power spectrum between FRB hosts and the LRG sample. Because our analysis uses ${\rm DM}_{\rm exc}$, the local DM overdensity in this expression is
\begin{equation}
\begin{split}
\Delta{\rm DM}_{{\rm local},i}(z)=&\left\langle{\rm DM}_{\rm diffuse}(z)\right\rangle \\
&+\frac{\left\langle{\rm DM}_{\rm host}\right\rangle}{1+z}-\overline{{\rm DM}}_{{\rm exc},i},
\end{split}
\label{eq:delta_dm_local}
\end{equation}
where $\overline{{\rm DM}}_{{\rm exc},i}$ is the mean extragalactic DM of the corresponding selected FRB sample. We approximate $P_{fg}(k,z)=b_{\rm FRB}(z)P_{mg}(k,z)$ and adopt $b_{\rm FRB}=1$ as a simple description of source clustering for this test.

With $\ell_{\rm loc}=800$, we hold the HOD and cosmological parameters at the sample with the highest posterior probability in the initial 2000-step fiducial run and vary $f_{\rm diffuse}$ and $\langle{\rm DM}_{\rm host}\rangle$. We retain the wide prior on $f_{\rm diffuse}$ and treat the host parameter as a signed statistical amplitude with a flat prior over the real line. At fixed remaining parameters, the model is linear in these two amplitudes, so we evaluate their marginalized distributions by exact integration of the Gaussian likelihood with these priors. We obtain $f_{\rm diffuse}=0.648\pm1.805$ and $\langle{\rm DM}_{\rm host}\rangle=972\pm5719\ {\rm pc\,cm^{-3}}$, with central 68\% intervals. Even with the HOD and cosmological parameters held fixed, the current data provide only weak constraints on both amplitudes when they are fitted simultaneously.

The FRB redshift distributions and source clustering also affect the predicted host contribution. Our common-shift test propagates a coherent displacement of the stacked redshift distributions, while their shapes and tails still depend on the adopted DM-redshift model. The host calculation also assumes a fixed FRB bias. More general uncertainties in these distributions and in source clustering remain important for interpreting the foreground DM signal. With larger samples and better redshift information, tomographic DM-galaxy correlations could themselves help constrain the FRB redshift distribution through the fraction of sources behind each foreground bin. Combining these measurements with FRB number-density correlations offers a way to distinguish the electron distribution from intrinsic source clustering \citep{Raikman2026}.

In conclusion, we have jointly analyzed the angular power spectra of CHIME Catalog 2 FRB DMs, DESI LIS extended LRGs, and Planck CMB lensing in three tomographic redshift bins. We use the galaxy auto-spectrum and galaxy-CMB lensing cross-spectrum to reduce degeneracies between galaxy occupation and the matter clustering amplitude in the DM-galaxy cross-spectrum. Combining these 3$\times$2-point measurements with BAO data and a BBN prior further reduces cosmological degeneracies by constraining cosmic geometry and the mean baryon density. Using sample-centered DM fields and the full joint Gaussian covariance, this framework yields $f_{\rm diffuse}=0.614^{+0.423}_{-0.420}$ with galaxy bias and background cosmology fitted jointly. This is an effective diffuse fraction within the adopted electron model, including gas in the IGM and intervening halos.

The current constraint is limited mainly by the small FRB sample, finite localization precision, and the large event-to-event scatter in host and local DM, and the broad diffuse-fraction posterior is compatible with a large diffuse baryon content. Our data-combination tests show how CMB lensing calibrates the HOD and matter amplitude, while BAO constrains the geometric parameters. The common redshift shift has little effect on the inferred diffuse amplitude, and imposing the physical prior gives $f_{\rm diffuse}=0.556^{+0.279}_{-0.308}$. The host test shows that the current data constrain $f_{\rm diffuse}$ only weakly when the host-associated DM amplitude is allowed to vary. Together, these results demonstrate the multi-tracer method and identify host contributions, source redshift distributions, and source clustering as major uncertainties in present-day baryon constraints. Future FRB samples with more events, improved localization, and better host and redshift information will enable tighter constraints, more accurate covariance estimates, and joint measurements of the diffuse baryon fraction, host contribution, and baryonic feedback effects.

\section*{acknowledgments}
We thank the anonymous referee for helpful comments. This work was supported by the National Natural Science
Foundation of China (NSFC, grant Nos. 12625304, 12393812
and 12273009).

\clearpage
\appendix
\section{Joint posterior distributions of all parameters}
\label{sec:appendix_a}
\begin{figure*}[!hb]
    \centering
    \includegraphics[width=0.90\textwidth]{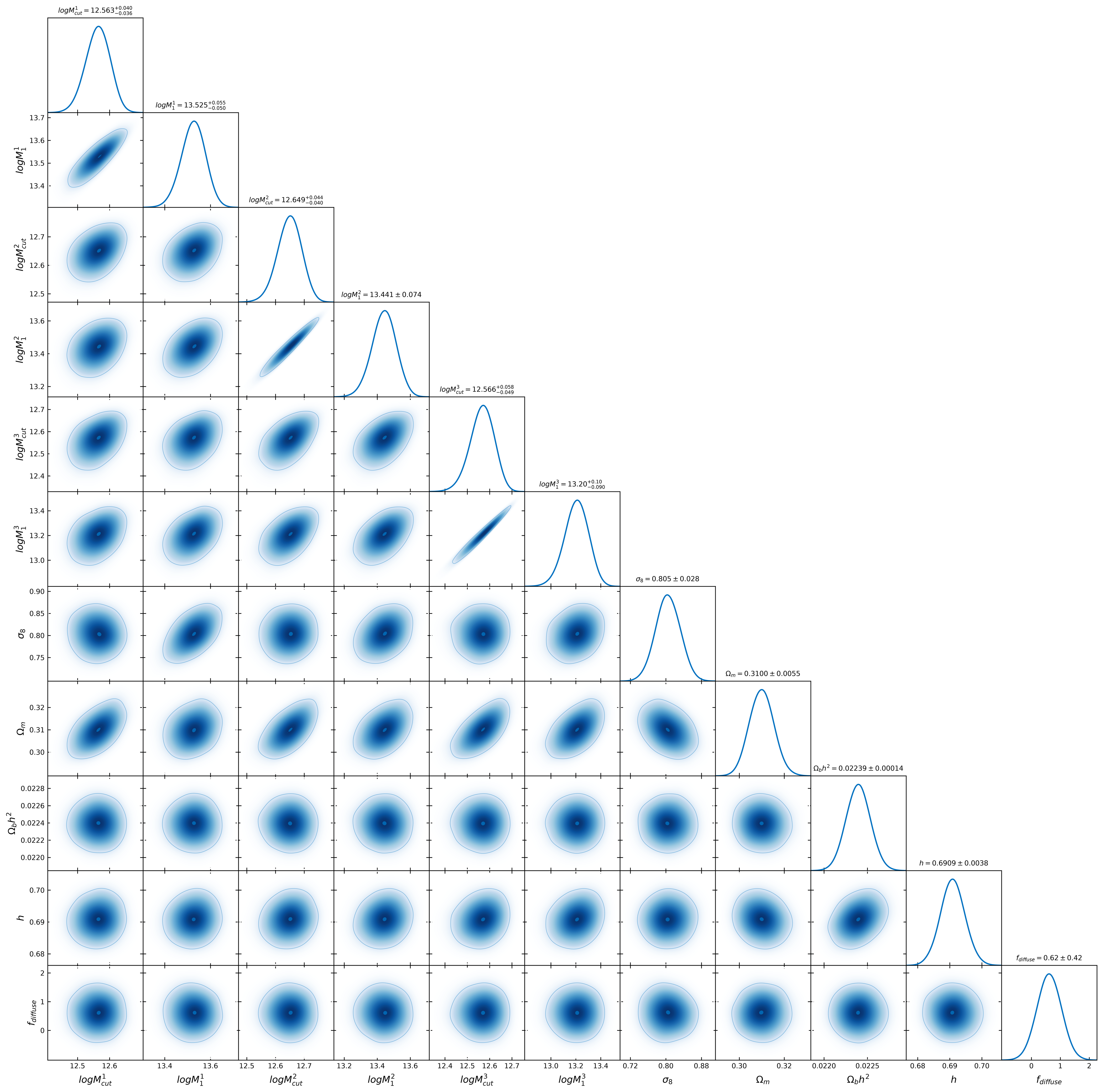}
    \caption{The corner plot including the posteriors of all 11 parameters in the fiducial inference.}
    \label{fig:full_corner}
\end{figure*}

\clearpage
\bibliography{reference}{}

\begin{thebibliography}{}
\expandafter\ifx\csname natexlab\endcsname\relax\def\natexlab#1{#1}\fi
\providecommand{\url}[1]{\href{#1}{#1}}
\providecommand{\dodoi}[1]{doi:~\href{http://doi.org/#1}{\nolinkurl{#1}}}
\providecommand{\doeprint}[1]{\href{http://ascl.net/#1}{\nolinkurl{http://ascl.net/#1}}}
\providecommand{\doarXiv}[1]{\href{https://arxiv.org/abs/#1}{\nolinkurl{https://arxiv.org/abs/#1}}}

\bibitem[{{Abdul Karim} {et~al.}(2025){Abdul Karim}, {Aguilar}, {Ahlen},
  {Alam}, {Allen}, {Allende Prieto}, {Alves}, {Anand}, {Andrade}, {Armengaud},
  {Aviles}, {Bailey}, {Baltay}, {Bansal}, {Bault}, {Behera}, {BenZvi},
  {Bianchi}, {Blake}, {Brieden}, {Brodzeller}, {Brooks}, {Buckley-Geer},
  {Burtin}, {Calderon}, {Canning}, {Rosell}, {Carrilho}, {Casas}, {Castander},
  {Charles}, {Chaussidon}, {Chaves-Montero}, {Chebat}, {Chen}, {Claybaugh},
  {Cole}, {Cooper}, {Cuceu}, {Dawson}, {de la Macorra}, {de Mattia}, {Deiosso},
  {Della Costa}, {Demina}, {Dey}, {Dey}, {Ding}, {Doel}, {Edelstein},
  {Eisenstein}, {Elbers}, {Fagrelius}, {Fanning}, {Fern{\'a}ndez-Garc{\'\i}a},
  {Ferraro}, {Font-Ribera}, {Forero-Romero}, {Frenk}, {Garcia-Quintero},
  {Garrison}, {Gazta{\~n}aga}, {Gil-Mar{\'\i}n}, {Gontcho A Gontcho},
  {Gonzalez}, {Gonzalez-Morales}, {Gordon}, {Green}, {Gutierrez}, {Guy},
  {Hadzhiyska}, {Hahn}, {He}, {Herbold}, {Herrera-Alcantar}, {Ho}, {Honscheid},
  {Howlett}, {Huterer}, {Ishak}, {Juneau}, {Kamble}, {Kara{\c{c}}ayl{\i}},
  {Kehoe}, {Kent}, {Kim}, {Kirkby}, {Kisner}, {Koposov}, {Kremin}, {Krolewski},
  {Lahav}, {Lamman}, {Landriau}, {Lang}, {Lasker}, {Le Goff}, {Le Guillou},
  {Leauthaud}, {Levi}, {Li}, {Li}, {Lodha}, {Lokken}, {Lozano-Rodr{\'\i}guez},
  {Magneville}, {Manera}, {Martini}, {Matthewson}, {Meisner},
  {Mena-Fern{\'a}ndez}, {Menegas}, {Mergulh{\~a}o}, {Miquel}, {Moustakas},
  {Mu{\~n}oz-Guti{\'e}rrez}, {Mu{\~n}oz-Santos}, {Myers}, {Nadathur}, {Naidoo},
  {Napolitano}, {Newman}, {Niz}, {Noriega}, {Paillas}, {Palanque-Delabrouille},
  {Pan}, {Peacock}, {Pellejero Ibanez}, {Percival}, {P{\'e}rez-Fern{\'a}ndez},
  {P{\'e}rez-R{\`a}fols}, {Pieri}, {Poppett}, {Prada}, {Rabinowitz},
  {Raichoor}, {Ram{\'\i}rez-P{\'e}rez}, {Rashkovetskyi}, {Ravoux}, {Rich},
  {Rocher}, {Rockosi}, {Rohlf}, {Rom{\'a}n-Herrera}, {Ross}, {Rossi},
  {Ruggeri}, {Ruhlmann-Kleider}, {Samushia}, {Sanchez}, {Sanders}, {Schlegel},
  {Schubnell}, {Seo}, {Shafieloo}, {Sharples}, {Silber}, {Sinigaglia},
  {Sprayberry}, {Tan}, {Tarl{\'e}}, {Taylor}, {Turner}, {Ure{\~n}a-L{\'o}pez},
  {Vaisakh}, {Valdes}, {Valogiannis}, {Vargas-Maga{\~n}a}, {Verde}, {Walther},
  {Weaver}, {Weinberg}, {White}, {Wolfson}, {Y{\`e}che}, {Yu}, {Zaborowski},
  {Zarrouk}, {Zhai}, {Zhang}, {Zhao}, {Zhao}, {Zhou}, {Zou}, \& {DESI
  Collaboration}}]{Karim2025}
{Abdul Karim}, M., {Aguilar}, J., {Ahlen}, S., {et~al.} 2025, \prd, 112,
  083515, \dodoi{10.1103/tr6y-kpc6}

\bibitem[{Aghanim {et~al.}(2020)Aghanim, Akrami, Ashdown, Aumont, Baccigalupi,
  Ballardini, Banday, Barreiro, Bartolo, Basak, Battye, Benabed, Bernard,
  Bersanelli, Bielewicz, Bock, Bond, Borrill, Bouchet, Boulanger, Bucher,
  Burigana, Butler, Calabrese, Cardoso, Carron, Challinor, Chiang, Chluba,
  Colombo, Combet, Contreras, Crill, Cuttaia, de~Bernardis, de~Zotti,
  Delabrouille, Delouis, Di~Valentino, Diego, Doré, Douspis, Ducout, Dupac,
  Dusini, Efstathiou, Elsner, Enßlin, Eriksen, Fantaye, Farhang, Fergusson,
  Fernandez-Cobos, Finelli, Forastieri, Frailis, Fraisse, Franceschi, Frolov,
  Galeotta, Galli, Ganga, Génova-Santos, Gerbino, Ghosh, González-Nuevo,
  Górski, Gratton, Gruppuso, Gudmundsson, Hamann, Handley, Hansen, Herranz,
  Hildebrandt, Hivon, Huang, Jaffe, Jones, Karakci, Keihänen, Keskitalo,
  Kiiveri, Kim, Kisner, Knox, Krachmalnicoff, Kunz, Kurki-Suonio, Lagache,
  Lamarre, Lasenby, Lattanzi, Lawrence, Le~Jeune, Lemos, Lesgourgues, Levrier,
  Lewis, Liguori, Lilje, Lilley, Lindholm, López-Caniego, Lubin, Ma,
  Macías-Pérez, Maggio, Maino, Mandolesi, Mangilli, Marcos-Caballero, Maris,
  Martin, Martinelli, Martínez-González, Matarrese, Mauri, McEwen, Meinhold,
  Melchiorri, Mennella, Migliaccio, Millea, Mitra, Miville-Deschênes,
  Molinari, Montier, Morgante, Moss, Natoli, Nørgaard-Nielsen, Pagano,
  Paoletti, Partridge, Patanchon, Peiris, Perrotta, Pettorino, Piacentini,
  Polastri, Polenta, Puget, Rachen, Reinecke, Remazeilles, Renzi, Rocha,
  Rosset, Roudier, Rubiño-Martín, Ruiz-Granados, Salvati, Sandri, Savelainen,
  Scott, Shellard, Sirignano, Sirri, Spencer, Sunyaev, Suur-Uski, Tauber,
  Tavagnacco, Tenti, Toffolatti, Tomasi, Trombetti, Valenziano, Valiviita,
  Van~Tent, Vibert, Vielva, Villa, Vittorio, Wandelt, Wehus, White, White,
  Zacchei, \& Zonca}]{Aghanim2020}
Aghanim, N., Akrami, Y., Ashdown, M., {et~al.} 2020, Astronomy and
  Astrophysics, 641, A6, \dodoi{10.1051/0004-6361/201833910}

\bibitem[{Alonso {et~al.}(2019)Alonso, Sanchez, Slosar, \&
  Collaboration}]{Alonso2019}
Alonso, D., Sanchez, J., Slosar, A., \& Collaboration, L. D. E.~S. 2019,
  Monthly Notices of the Royal Astronomical Society, 484, 4127–4151,
  \dodoi{10.1093/mnras/stz093}

\bibitem[{{Anbajagane} {et~al.}(2024){Anbajagane}, {Pandey}, \&
  {Chang}}]{Anbajagane2024}
{Anbajagane}, D., {Pandey}, S., \& {Chang}, C. 2024, The Open Journal of
  Astrophysics, 7, 108, \dodoi{10.33232/001c.126788}

\bibitem[{{Aubourg} {et~al.}(2015){Aubourg}, {Bailey}, {Bautista}, {Beutler},
  {Bhardwaj}, {Bizyaev}, {Blanton}, {Blomqvist}, {Bolton}, {Bovy},
  {Brewington}, {Brinkmann}, {Brownstein}, {Burden}, {Busca}, {Carithers},
  {Chuang}, {Comparat}, {Croft}, {Cuesta}, {Dawson}, {Delubac}, {Eisenstein},
  {Font-Ribera}, {Ge}, {Le Goff}, {Gontcho}, {Gott}, {Gunn}, {Guo}, {Guy},
  {Hamilton}, {Ho}, {Honscheid}, {Howlett}, {Kirkby}, {Kitaura}, {Kneib},
  {Lee}, {Long}, {Lupton}, {Maga{\~n}a}, {Malanushenko}, {Malanushenko},
  {Manera}, {Maraston}, {Margala}, {McBride}, {Miralda-Escud{\'e}}, {Myers},
  {Nichol}, {Noterdaeme}, {Nuza}, {Olmstead}, {Oravetz}, {P{\^a}ris},
  {Padmanabhan}, {Palanque-Delabrouille}, {Pan}, {Pellejero-Ibanez},
  {Percival}, {Petitjean}, {Pieri}, {Prada}, {Reid}, {Rich}, {Roe}, {Ross},
  {Ross}, {Rossi}, {Rubi{\~n}o-Mart{\'\i}n}, {S{\'a}nchez}, {Samushia},
  {G{\'e}nova-Santos}, {Sc{\'o}ccola}, {Schlegel}, {Schneider}, {Seo},
  {Sheldon}, {Simmons}, {Skibba}, {Slosar}, {Strauss}, {Thomas}, {Tinker},
  {Tojeiro}, {Vazquez}, {Viel}, {Wake}, {Weaver}, {Weinberg}, {Wood-Vasey},
  {Y{\`e}che}, {Zehavi}, {Zhao}, \& {BOSS Collaboration}}]{Aubourg2015}
{Aubourg}, {\'E}., {Bailey}, S., {Bautista}, J.~E., {et~al.} 2015, \prd, 92,
  123516, \dodoi{10.1103/PhysRevD.92.123516}

\bibitem[{{Carron} {et~al.}(2022){Carron}, {Mirmelstein}, \&
  {Lewis}}]{Carron2022}
{Carron}, J., {Mirmelstein}, M., \& {Lewis}, A. 2022, Journal of Cosmology and
  Astroparticle Physics, 2022, 039, \dodoi{10.1088/1475-7516/2022/09/039}

\bibitem[{{Chen} \& {Remazeilles}(2022)}]{Chen2022}
{Chen}, T., \& {Remazeilles}, M. 2022, Monthly Notices of the Royal
  Astronomical Society, 514, 596, \dodoi{10.1093/mnras/stac1436}

\bibitem[{{Chime/Frb Collaboration} {et~al.}(2026){Chime/Frb Collaboration},
  {Abbott}, {Andersen}, {Andrew}, {Bandura}, {Bhardwaj}, {Bhusare}, {Brar},
  {Cassanelli}, {Chatterjee}, {Cliche}, {Cook}, {Curtin}, {Dobbs}, {Dong},
  {Eadie}, {Eftekhari}, {Fonseca}, {Gaensler}, {Good}, {Halpern}, {Hessels},
  {Ibik}, {Jain}, {Joseph}, {Kader}, {Kaspi}, {Khan}, {Kharel}, {Kumar},
  {Landecker}, {Lang}, {Lanman}, {L'Argent}, {Lazda}, {Leung}, {Li}, {Lintott},
  {Main}, {Masui}, {Mate}, {McGregor}, {McKinven}, {Mena-Parra}, {Meyers},
  {Michilli}, {Ng}, {Ng}, {Nimmo}, {Noble}, {Pandhi}, {Patil}, {Pearlman},
  {Pen}, {Pleunis}, {Prochaska}, {Rafiei-Ravandi}, {Ransom}, {Renard},
  {Sammons}, {Sand}, {Scholz}, {Shah}, {Shin}, {Siegel}, {Sirota}, {Smith},
  {Stairs}, {Stenning}, {Tendulkar}, {Vanderlinde}, {Walmsley}, {Wang}, \&
  {Wulf}}]{FRBCollaboration2026}
{Chime/Frb Collaboration}, {Abbott}, T., {Andersen}, B.~C., {et~al.} 2026,
  \apjs, 283, 34, \dodoi{10.3847/1538-4365/ae3828}

\bibitem[{{Chisari} {et~al.}(2019){Chisari}, {Alonso}, {Krause}, {Leonard},
  {Bull}, {Neveu}, {Villarreal}, {Singh}, {McClintock}, {Ellison}, {Du},
  {Zuntz}, {Mead}, {Joudaki}, {Lorenz}, {Tr{\"o}ster}, {Sanchez}, {Lanusse},
  {Ishak}, {Hlozek}, {Blazek}, {Campagne}, {Almoubayyed}, {Eifler}, {Kirby},
  {Kirkby}, {Plaszczynski}, {Slosar}, {Vrastil}, {Wagoner}, \& {LSST Dark
  Energy Science Collaboration}}]{Chisari2019}
{Chisari}, N.~E., {Alonso}, D., {Krause}, E., {et~al.} 2019, \apjs, 242, 2,
  \dodoi{10.3847/1538-4365/ab1658}

\bibitem[{Connor {et~al.}(2025)Connor, Ravi, Sharma, Ocker, Faber, Hallinan,
  Harnach, Hellbourg, Hobbs, Hodge, Hodges, Kosogorov, Lamb, Law, Rasmussen,
  Sherman, Somalwar, Weinreb, Woody, \& Konietzka}]{Connor2025}
Connor, L., Ravi, V., Sharma, K., {et~al.} 2025, Nature Astronomy, 9,
  1226–1239, \dodoi{10.1038/s41550-025-02566-y}

\bibitem[{{Cooke} {et~al.}(2018){Cooke}, {Pettini}, \& {Steidel}}]{Cooke2018}
{Cooke}, R.~J., {Pettini}, M., \& {Steidel}, C.~C. 2018, The Astrophysical
  Journal, 855, 102, \dodoi{10.3847/1538-4357/aaab53}

\bibitem[{{Cordes} \& {Lazio}(2002)}]{Cordes2002}
{Cordes}, J.~M., \& {Lazio}, T.~J.~W. 2002, arXiv e-prints, astroph/0207156,
  \dodoi{10.48550/arXiv.astro-ph/0207156}

\bibitem[{{Dai} \& {Xia}(2021)}]{Dai2021}
{Dai}, J.-P., \& {Xia}, J.-Q. 2021, Monthly Notices of the Royal Astronomical
  Society, 503, 4576, \dodoi{10.1093/mnras/stab785}

\bibitem[{{Dey} {et~al.}(2019){Dey}, {Schlegel}, {Lang}, {Blum}, {Burleigh},
  {Fan}, {Findlay}, {Finkbeiner}, {Herrera}, {Juneau}, {Landriau}, {Levi},
  {McGreer}, {Meisner}, {Myers}, {Moustakas}, {Nugent}, {Patej}, {Schlafly},
  {Walker}, {Valdes}, {Weaver}, {Y{\`e}che}, {Zou}, {Zhou}, {Abareshi},
  {Abbott}, {Abolfathi}, {Aguilera}, {Alam}, {Allen}, {Alvarez}, {Annis},
  {Ansarinejad}, {Aubert}, {Beechert}, {Bell}, {BenZvi}, {Beutler}, {Bielby},
  {Bolton}, {Brice{\~n}o}, {Buckley-Geer}, {Butler}, {Calamida}, {Carlberg},
  {Carter}, {Casas}, {Castander}, {Choi}, {Comparat}, {Cukanovaite}, {Delubac},
  {DeVries}, {Dey}, {Dhungana}, {Dickinson}, {Ding}, {Donaldson}, {Duan},
  {Duckworth}, {Eftekharzadeh}, {Eisenstein}, {Etourneau}, {Fagrelius},
  {Farihi}, {Fitzpatrick}, {Font-Ribera}, {Fulmer}, {G{\"a}nsicke},
  {Gaztanaga}, {George}, {Gerdes}, {Gontcho}, {Gorgoni}, {Green}, {Guy},
  {Harmer}, {Hernandez}, {Honscheid}, {Huang}, {James}, {Jannuzi}, {Jiang},
  {Joyce}, {Karcher}, {Karkar}, {Kehoe}, {Kneib}, {Kueter-Young}, {Lan},
  {Lauer}, {Le Guillou}, {Le Van Suu}, {Lee}, {Lesser}, {Perreault Levasseur},
  {Li}, {Mann}, {Marshall}, {Mart{\'\i}nez-V{\'a}zquez}, {Martini}, {du Mas des
  Bourboux}, {McManus}, {Meier}, {M{\'e}nard}, {Metcalfe},
  {Mu{\~n}oz-Guti{\'e}rrez}, {Najita}, {Napier}, {Narayan}, {Newman}, {Nie},
  {Nord}, {Norman}, {Olsen}, {Paat}, {Palanque-Delabrouille}, {Peng},
  {Poppett}, {Poremba}, {Prakash}, {Rabinowitz}, {Raichoor}, {Rezaie},
  {Robertson}, {Roe}, {Ross}, {Ross}, {Rudnick}, {Safonova}, {Saha},
  {S{\'a}nchez}, {Savary}, {Schweiker}, {Scott}, {Seo}, {Shan}, {Silva},
  {Slepian}, {Soto}, {Sprayberry}, {Staten}, {Stillman}, {Stupak}, {Summers},
  {Sien Tie}, {Tirado}, {Vargas-Maga{\~n}a}, {Vivas}, {Wechsler}, {Williams},
  {Yang}, {Yang}, {Yapici}, {Zaritsky}, {Zenteno}, {Zhang}, {Zhang}, {Zhou}, \&
  {Zhou}}]{Dey2019}
{Dey}, A., {Schlegel}, D.~J., {Lang}, D., {et~al.} 2019, The Astronomical
  Journal, 157, 168, \dodoi{10.3847/1538-3881/ab089d}

\bibitem[{{Duffy} {et~al.}(2008){Duffy}, {Schaye}, {Kay}, \& {Dalla
  Vecchia}}]{Duffy2008}
{Duffy}, A.~R., {Schaye}, J., {Kay}, S.~T., \& {Dalla Vecchia}, C. 2008,
  \mnras, 390, L64, \dodoi{10.1111/j.1745-3933.2008.00537.x}

\bibitem[{Foreman-Mackey {et~al.}(2013)Foreman-Mackey, Hogg, Lang, \&
  Goodman}]{ForemanMackey2013}
Foreman-Mackey, D., Hogg, D.~W., Lang, D., \& Goodman, J. 2013, Publications of
  the Astronomical Society of the Pacific, 125, 306, \dodoi{10.1086/670067}

\bibitem[{Gao {et~al.}(2025)Gao, Wu, Hu, Yi, Zhou, Wang, \& Dai}]{Gao2025}
Gao, D.~H., Wu, Q., Hu, J.~P., {et~al.} 2025, Astronomy and Astrophysics, 698,
  A215, \dodoi{10.1051/0004-6361/202453006}

\bibitem[{{Garc{\'i}a-Garc{\'i}a} {et~al.}(2019){Garc{\'i}a-Garc{\'i}a},
  {Alonso}, \& {Bellini}}]{GarciaGarcia2019}
{Garc{\'i}a-Garc{\'i}a}, C., {Alonso}, D., \& {Bellini}, E. 2019, Journal of
  Cosmology and Astroparticle Physics, 2019, 043,
  \dodoi{10.1088/1475-7516/2019/11/043}

\bibitem[{{Khrykin} {et~al.}(2024){Khrykin}, {Ata}, {Lee}, {Simha}, {Huang},
  {Prochaska}, {Tejos}, {Bannister}, {Cooke}, {Day}, {Deller}, {Glowacki},
  {Gordon}, {James}, {Marnoch}, {Shannon}, {Zhang}, \&
  {Bernales-Cortes}}]{Khrykin2024}
{Khrykin}, I.~S., {Ata}, M., {Lee}, K.-G., {et~al.} 2024, The Astrophysical
  Journal, 973, 151, \dodoi{10.3847/1538-4357/ad6567}

\bibitem[{{Kilbinger}(2015)}]{Kilbinger2015}
{Kilbinger}, M. 2015, Reports on Progress in Physics, 78, 086901,
  \dodoi{10.1088/0034-4885/78/8/086901}

\bibitem[{{Lesgourgues} \& {Pastor}(2006)}]{Lesgourgues2006}
{Lesgourgues}, J., \& {Pastor}, S. 2006, \physrep, 429, 307,
  \dodoi{10.1016/j.physrep.2006.04.001}

\bibitem[{{Lewis} \& {Challinor}(2006)}]{Lewis2006}
{Lewis}, A., \& {Challinor}, A. 2006, Physics Reports, 429, 1,
  \dodoi{10.1016/j.physrep.2006.03.002}

\bibitem[{{Li} {et~al.}(2020){Li}, {Gao}, {Wei}, {Yang}, {Zhang}, \&
  {Zhu}}]{Li2020}
{Li}, Z., {Gao}, H., {Wei}, J.-J., {et~al.} 2020, Monthly Notices of the Royal
  Astronomical Society, 496, L28, \dodoi{10.1093/mnrasl/slaa070}

\bibitem[{Limber(1953)}]{Limber1953}
Limber, D.~N. 1953, The Astrophysical Journal, 117, 134, \dodoi{10.1086/145672}

\bibitem[{Lorimer {et~al.}(2007)Lorimer, Bailes, McLaughlin, Narkevic, \&
  Crawford}]{Lorimer2007}
Lorimer, D.~R., Bailes, M., McLaughlin, M.~A., Narkevic, D.~J., \& Crawford, F.
  2007, Science, 318, 777, \dodoi{10.1126/science.1147532}

\bibitem[{{LoVerde} \& {Afshordi}(2008)}]{LoVerde2008}
{LoVerde}, M., \& {Afshordi}, N. 2008, \prd, 78, 123506,
  \dodoi{10.1103/PhysRevD.78.123506}

\bibitem[{{Macquart} {et~al.}(2020){Macquart}, {Prochaska}, {McQuinn},
  {Bannister}, {Bhandari}, {Day}, {Deller}, {Ekers}, {James}, {Marnoch},
  {Os{\l}owski}, {Phillips}, {Ryder}, {Scott}, {Shannon}, \&
  {Tejos}}]{Macquart2020}
{Macquart}, J.~P., {Prochaska}, J.~X., {McQuinn}, M., {et~al.} 2020, Nature,
  581, 391, \dodoi{10.1038/s41586-020-2300-2}

\bibitem[{{McQuinn}(2014)}]{McQuinn2014}
{McQuinn}, M. 2014, \apjl, 780, L33, \dodoi{10.1088/2041-8205/780/2/L33}

\bibitem[{{Mead} {et~al.}(2021){Mead}, {Brieden}, {Tr{\"o}ster}, \&
  {Heymans}}]{Mead2021}
{Mead}, A.~J., {Brieden}, S., {Tr{\"o}ster}, T., \& {Heymans}, C. 2021, Monthly
  Notices of the Royal Astronomical Society, 502, 1401,
  \dodoi{10.1093/mnras/stab082}

\bibitem[{{Navarro} {et~al.}(1997){Navarro}, {Frenk}, \& {White}}]{Navarro1997}
{Navarro}, J.~F., {Frenk}, C.~S., \& {White}, S. D.~M. 1997, \apj, 490, 493,
  \dodoi{10.1086/304888}

\bibitem[{{Nicola} {et~al.}(2021){Nicola}, {Garc{\'i}a-Garc{\'i}a}, {Alonso},
  {Dunkley}, {Ferreira}, {Slosar}, \& {Spergel}}]{Nicola2021}
{Nicola}, A., {Garc{\'i}a-Garc{\'i}a}, C., {Alonso}, D., {et~al.} 2021, Journal
  of Cosmology and Astroparticle Physics, 2021, 067,
  \dodoi{10.1088/1475-7516/2021/03/067}

\bibitem[{{Okamoto} \& {Hu}(2003)}]{Okamoto2003}
{Okamoto}, T., \& {Hu}, W. 2003, Physical Review D, 67, 083002,
  \dodoi{10.1103/PhysRevD.67.083002}

\bibitem[{{Planck Collaboration} {et~al.}(2020){Planck Collaboration},
  {Aghanim}, {Akrami}, {Ashdown}, {Aumont}, {Baccigalupi}, {Ballardini},
  {Banday}, {Barreiro}, {Bartolo}, {Basak}, {Benabed}, {Bernard}, {Bersanelli},
  {Bielewicz}, {Bock}, {Bond}, {Borrill}, {Bouchet}, {Boulanger}, {Bucher},
  {Burigana}, {Calabrese}, {Cardoso}, {Carron}, {Challinor}, {Chiang},
  {Colombo}, {Combet}, {Crill}, {Cuttaia}, {de Bernardis}, {de Zotti},
  {Delabrouille}, {Di Valentino}, {Diego}, {Dor{\'e}}, {Douspis}, {Ducout},
  {Dupac}, {Efstathiou}, {Elsner}, {En{\ss}lin}, {Eriksen}, {Fantaye},
  {Fernandez-Cobos}, {Finelli}, {Forastieri}, {Frailis}, {Fraisse},
  {Franceschi}, {Frolov}, {Galeotta}, {Galli}, {Ganga}, {G{\'e}nova-Santos},
  {Gerbino}, {Ghosh}, {Gonz{\'a}lez-Nuevo}, {G{\'o}rski}, {Gratton},
  {Gruppuso}, {Gudmundsson}, {Hamann}, {Handley}, {Hansen}, {Herranz}, {Hivon},
  {Huang}, {Jaffe}, {Jones}, {Karakci}, {Keih{\"a}nen}, {Keskitalo}, {Kiiveri},
  {Kim}, {Knox}, {Krachmalnicoff}, {Kunz}, {Kurki-Suonio}, {Lagache},
  {Lamarre}, {Lasenby}, {Lattanzi}, {Lawrence}, {Le Jeune}, {Levrier}, {Lewis},
  {Liguori}, {Lilje}, {Lindholm}, {L{\'o}pez-Caniego}, {Lubin}, {Ma},
  {Mac{\'\i}as-P{\'e}rez}, {Maggio}, {Maino}, {Mandolesi}, {Mangilli},
  {Marcos-Caballero}, {Maris}, {Martin}, {Mart{\'\i}nez-Gonz{\'a}lez},
  {Matarrese}, {Mauri}, {McEwen}, {Melchiorri}, {Mennella}, {Migliaccio},
  {Miville-Desch{\^e}nes}, {Molinari}, {Moneti}, {Montier}, {Morgante}, {Moss},
  {Natoli}, {Pagano}, {Paoletti}, {Partridge}, {Patanchon}, {Perrotta},
  {Pettorino}, {Piacentini}, {Polastri}, {Polenta}, {Puget}, {Rachen},
  {Reinecke}, {Remazeilles}, {Renzi}, {Rocha}, {Rosset}, {Roudier},
  {Rubi{\~n}o-Mart{\'\i}n}, {Ruiz-Granados}, {Salvati}, {Sandri}, {Savelainen},
  {Scott}, {Sirignano}, {Sunyaev}, {Suur-Uski}, {Tauber}, {Tavagnacco},
  {Tenti}, {Toffolatti}, {Tomasi}, {Trombetti}, {Valiviita}, {Van Tent},
  {Vielva}, {Villa}, {Vittorio}, {Wandelt}, {Wehus}, {White}, {White},
  {Zacchei}, \& {Zonca}}]{PlanckLensing2020}
{Planck Collaboration}, {Aghanim}, N., {Akrami}, Y., {et~al.} 2020, Astronomy
  and Astrophysics, 641, A8, \dodoi{10.1051/0004-6361/201833886}

\bibitem[{Prochaska \& Zheng(2019)}]{Prochaska2019}
Prochaska, J.~X., \& Zheng, Y. 2019, Monthly Notices of the Royal Astronomical
  Society, 485, 648, \dodoi{10.1093/mnras/stz261}

\bibitem[{Rafiei-Ravandi {et~al.}(2021)Rafiei-Ravandi, Smith, Li, Masui,
  Josephy, Dobbs, Lang, Bhardwaj, Patel, Bandura, Berger, Boyle, Brar,
  Breitman, Cassanelli, Chawla, Adam~Dong, Fonseca, Gaensler, Giri, Good,
  Halpern, Kaczmarek, Kaspi, Leung, Lin, Mena-Parra, Meyers, Michilli,
  Münchmeyer, Ng, Petroff, Pleunis, Rahman, Sanghavi, Scholz, Shin, Stairs,
  Tendulkar, Vanderlinde, \& Zwaniga}]{RafieiRavandi2021}
Rafiei-Ravandi, M., Smith, K.~M., Li, D., {et~al.} 2021, The Astrophysical
  Journal, 922, \dodoi{10.3847/1538-4357/ac1dab}

\bibitem[{Rafiei-Ravandi {et~al.}(2024)Rafiei-Ravandi, Smith, Michilli,
  Pleunis, Bhardwaj, Dobbs, Eadie, Fonseca, Gaensler, Kaczmarek, Kaspi, Leung,
  Li, Masui, Pandhi, Pearlman, Petroff, Rahman, Scholz, \&
  Stenning}]{RafieiRavandi2024}
Rafiei-Ravandi, M., Smith, K.~M., Michilli, D., {et~al.} 2024, The
  Astrophysical Journal, 961, 177, \dodoi{10.3847/1538-4357/ad0c59}

\bibitem[{{Raikman} {et~al.}(2026){Raikman}, {Wang}, {Masui}, \&
  {Andrew}}]{Raikman2026}
{Raikman}, R., {Wang}, H., {Masui}, K., \& {Andrew}, S. 2026, arXiv e-prints,
  arXiv:2607.26135, \dodoi{10.48550/arXiv.2607.26135}

\bibitem[{{Sailer} {et~al.}(2025){Sailer}, {Kim}, {Ferraro}, {Madhavacheril},
  {White}, {Abril-Cabezas}, {Aguilar}, {Ahlen}, {Richard Bond}, {Brooks},
  {Burtin}, {Calabrese}, {Chen}, {Choi}, {Claybaugh}, {Dawson}, {de la
  Macorra}, {DeRose}, {Dey}, {Dey}, {Doel}, {Dunkley}, {Embil-Villagra},
  {Farren}, {Font-Ribera}, {Forero-Romero}, {Gazta{\~n}aga}, {Gluscevic},
  {Gontcho A Gontcho}, {Honscheid}, {Howlett}, {Juneau}, {Kirkby}, {Kisner},
  {Kremin}, {Landriau}, {LeGuillou}, {Manera}, {Meisner}, {Miquel}, {Moodley},
  {Moustakas}, {Niemack}, {Niz}, {Palanque-Delabrouille}, {Percival}, {Prada},
  {Qu}, {Rossi}, {Sanchez}, {Schaan}, {Schlafly}, {Schlegel}, {Schubnell},
  {Sehgal}, {Seo}, {Sherwin}, {Sif{\'o}n}, {Sprayberry}, {Staggs}, {Tarl{\'e}},
  {Weaver}, {Y{\`e}che}, {Zhou}, \& {Zou}}]{Sailer2025}
{Sailer}, N., {Kim}, J., {Ferraro}, S., {et~al.} 2025, Journal of Cosmology and
  Astroparticle Physics, 2025, 008, \dodoi{10.1088/1475-7516/2025/06/008}

\bibitem[{{Schneider} {et~al.}(2019){Schneider}, {Teyssier}, {Stadel},
  {Chisari}, {Le Brun}, {Amara}, \& {Refregier}}]{Schneider2019}
{Schneider}, A., {Teyssier}, R., {Stadel}, J., {et~al.} 2019, \jcap, 2019, 020,
  \dodoi{10.1088/1475-7516/2019/03/020}

\bibitem[{Sharma {et~al.}(2025)Sharma, Krause, Ravi, Reischke, Connor,
  Pranjal~R., \& Anbajagane}]{Sharma2026}
Sharma, K., Krause, E., Ravi, V., {et~al.} 2025, Probing baryonic feedback and
  cosmology with 3$\times$2-point statistic of FRBs and galaxies,
  \dodoi{10.48550/arXiv.2509.05866}

\bibitem[{Sharma {et~al.}(2026)Sharma, Krause, Ravi, Anbajagane, Connor, Wu,
  Ferraro, Grandis, Alonso, Chiang, Law, S., McCarty, \& Pandey}]{Sharma2026b}
---. 2026, arXiv e-prints.
\newblock \doarXiv{2604.22105}

\bibitem[{Shull {et~al.}(2012)Shull, Smith, \& Danforth}]{Shull2012}
Shull, J.~M., Smith, B.~D., \& Danforth, C.~W. 2012, The Astrophysical Journal,
  759, 23, \dodoi{10.1088/0004-637x/759/1/23}

\bibitem[{{Tinker} {et~al.}(2008){Tinker}, {Kravtsov}, {Klypin}, {Abazajian},
  {Warren}, {Yepes}, {Gottl{\"o}ber}, \& {Holz}}]{Tinker2008}
{Tinker}, J., {Kravtsov}, A.~V., {Klypin}, A., {et~al.} 2008, \apj, 688, 709,
  \dodoi{10.1086/591439}

\bibitem[{{Tinker} {et~al.}(2010){Tinker}, {Robertson}, {Kravtsov}, {Klypin},
  {Warren}, {Yepes}, \& {Gottl{\"o}ber}}]{Tinker2010}
{Tinker}, J.~L., {Robertson}, B.~E., {Kravtsov}, A.~V., {et~al.} 2010, \apj,
  724, 878, \dodoi{10.1088/0004-637X/724/2/878}

\bibitem[{{Walters} {et~al.}(2019){Walters}, {Ma}, {Sievers}, \&
  {Weltman}}]{Walters2019}
{Walters}, A., {Ma}, Y.-Z., {Sievers}, J., \& {Weltman}, A. 2019, \prd, 100,
  103519, \dodoi{10.1103/PhysRevD.100.103519}

\bibitem[{{Walters} {et~al.}(2018){Walters}, {Weltman}, {Gaensler}, {Ma}, \&
  {Witzemann}}]{Walters2018}
{Walters}, A., {Weltman}, A., {Gaensler}, B.~M., {Ma}, Y.-Z., \& {Witzemann},
  A. 2018, The Astrophysical Journal, 856, 65, \dodoi{10.3847/1538-4357/aaaf6b}

\bibitem[{{Wang} \& {Wei}(2023)}]{Wang2023}
{Wang}, B., \& {Wei}, J.-J. 2023, The Astrophysical Journal, 944, 50,
  \dodoi{10.3847/1538-4357/acb2c8}

\bibitem[{{Wang} {et~al.}(2026){Wang}, {Jia}, {Gao}, \& {Dai}}]{Wang2026}
{Wang}, F., {Jia}, X., {Gao}, D., \& {Dai}, Z. 2026, Research in Astronomy and
  Astrophysics, 26, 084010, \dodoi{10.1088/1674-4527/ae8428}

\bibitem[{{Wang} {et~al.}(2022){Wang}, {Zhang}, {Dai}, \& {Cheng}}]{Wang2022}
{Wang}, F.~Y., {Zhang}, G.~Q., {Dai}, Z.~G., \& {Cheng}, K.~S. 2022, Nature
  Communications, 13, 4382, \dodoi{10.1038/s41467-022-31923-y}

\bibitem[{Wang {et~al.}(2025)Wang, Masui, Andrew, Fonseca, Gaensler, Joseph,
  Kaspi, Kharel, Lanman, Leung, Mas-Ribas, Mena-Parra, Nimmo, Pearlman, Pen,
  Prochaska, Raikman, Shin, Siegel, Smith, \& Stairs}]{Wang2025}
Wang, H., Masui, K., Andrew, S., {et~al.} 2025, Measurement of the
  Dispersion-Galaxy Cross-Power Spectrum with the Second CHIME/FRB Catalog,
  \dodoi{10.48550/arXiv.2506.08932}

\bibitem[{Wolz {et~al.}(2025)Wolz, Alonso, \& Nicola}]{Wolz2025}
Wolz, K., Alonso, D., \& Nicola, A. 2025, Journal of Cosmology and
  Astroparticle Physics, 2025, 028, \dodoi{10.1088/1475-7516/2025/01/028}

\bibitem[{{Wolz} {et~al.}(2026){Wolz}, {Farah}, {Reischke}, {Alonso}, \&
  {Nicola}}]{Wolz2026}
{Wolz}, K., {Farah}, E., {Reischke}, R., {Alonso}, D., \& {Nicola}, A. 2026,
  arXiv e-prints, arXiv:2607.14843, \dodoi{10.48550/arXiv.2607.14843}

\bibitem[{{Yang} {et~al.}(2022){Yang}, {Wu}, \& {Wang}}]{Yang2022}
{Yang}, K.~B., {Wu}, Q., \& {Wang}, F.~Y. 2022, The Astrophysical Journal
  Letters, 940, L29, \dodoi{10.3847/2041-8213/aca145}

\bibitem[{{Yuan} {et~al.}(2024){Yuan}, {Zhang}, {Ross}, {Donald-McCann},
  {Hadzhiyska}, {Wechsler}, {Zheng}, {Alam}, {Gonzalez-Perez}, {Aguilar},
  {Ahlen}, {Bianchi}, {Brooks}, {de la Macorra}, {Fanning}, {Forero-Romero},
  {Honscheid}, {Ishak}, {Kehoe}, {Lasker}, {Landriau}, {Manera}, {Martini},
  {Meisner}, {Miquel}, {Moustakas}, {Nadathur}, {Newman}, {Nie}, {Percival},
  {Poppett}, {Rocher}, {Rossi}, {Sanchez}, {Samushia}, {Schubnell}, {Seo},
  {Tarl{\'e}}, {Weaver}, {Yu}, {Zhou}, \& {Zou}}]{Yuan2024}
{Yuan}, S., {Zhang}, H., {Ross}, A.~J., {et~al.} 2024, \mnras, 530, 947,
  \dodoi{10.1093/mnras/stae359}

\bibitem[{Zhai {et~al.}(2026)Zhai, Wang, Dai, \& Cen}]{Zhai2026}
Zhai, D.-H., Wang, F.~Y., Dai, Z.-G., \& Cen, R. 2026, Locating the missing
  baryons in the warm-hot intergalactic medium with fast radio bursts and the
  Sunyaev-Zel'dovich effect.
\newblock \doarXiv{2608.09014}

\bibitem[{{Zhang}(2023)}]{Zhang2023}
{Zhang}, B. 2023, Rev. Mod. Phys., 95, 035005,
  \dodoi{10.1103/RevModPhys.95.035005}

\bibitem[{{Zhang} {et~al.}(2020){Zhang}, {Yu}, {He}, \& {Wang}}]{Zhang2020}
{Zhang}, G.~Q., {Yu}, H., {He}, J.~H., \& {Wang}, F.~Y. 2020, \apj, 900, 170,
  \dodoi{10.3847/1538-4357/abaa4a}

\bibitem[{{Zhang} {et~al.}(2021){Zhang}, {Yan}, {Li}, {Zhang}, \&
  {Wang}}]{Zhang2021}
{Zhang}, Z.~J., {Yan}, K., {Li}, C.~M., {Zhang}, G.~Q., \& {Wang}, F.~Y. 2021,
  \apj, 906, 49, \dodoi{10.3847/1538-4357/abceb9}

\bibitem[{{Zheng} {et~al.}(2007){Zheng}, {Coil}, \& {Zehavi}}]{Zheng2007}
{Zheng}, Z., {Coil}, A.~L., \& {Zehavi}, I. 2007, \apj, 667, 760,
  \dodoi{10.1086/521074}

\bibitem[{{Zhou} {et~al.}(2023){Zhou}, {Ferraro}, {White}, {DeRose}, {Sailer},
  {Aguilar}, {Ahlen}, {Bailey}, {Brooks}, {Claybaugh}, {Dawson}, {de la
  Macorra}, {Dey}, {Doel}, {Font-Ribera}, {Forero-Romero}, {Gontcho A Gontcho},
  {Guy}, {Kremin}, {Lambert}, {Le Guillou}, {Levi}, {Magneville}, {Manera},
  {Meisner}, {Miquel}, {Moustakas}, {Myers}, {Newman}, {Nie}, {Percival},
  {Rezaie}, {Rossi}, {Sanchez}, {Schlegel}, {Schubnell}, {Seo}, {Tarl{\'e}}, \&
  {Zhou}}]{Zhou2023}
{Zhou}, R., {Ferraro}, S., {White}, M., {et~al.} 2023, Journal of Cosmology and
  Astroparticle Physics, 2023, 097, \dodoi{10.1088/1475-7516/2023/11/097}

\end{thebibliography}
\bibliographystyle{aasjournal}

\end{document}